%% file: tse_main.tex
\documentclass[letterpaper,journal]{IEEEtran}

\usepackage[nocompress]{cite}

\usepackage{amsmath,amssymb,amsfonts}

\usepackage{graphicx}
\usepackage[
    caption=false,
    font=footnotesize,
    labelfont=sf,
    textfont=sf
]{subfig}

\usepackage{tabularx}
\usepackage{adjustbox}
\usepackage{booktabs}
\usepackage{multirow}

\usepackage{algorithmic}

\usepackage{listings}

\usepackage{textcomp}
\usepackage{xcolor}
\usepackage[normalem]{ulem}
\usepackage{pdflscape}
\usepackage{subcaption}
\usepackage[caption=false,font=footnotesize]{subfig}
\usepackage[hidelinks]{hyperref}
\usepackage[most]{tcolorbox}

\usepackage{balance}

\begin{document}

\newcommand{\marvellous}[1]{{\color{red}#1}}
\newcommand{\nimmi}[1]{{\color{blue}#1}}

\newcommand{\RqOne}{RQ1 (Incubation): When does toxicity first become observable in a project?}
\newcommand{\RqTwo}{RQ2 (Retention): How long do developers remain active in projects after being directly targeted by toxic comments?}
\newcommand{\RqThree}{RQ3 (Characterization): What characterizes developer dropout following direct exposure to toxicity?}
\newcommand{\tool}{\textsc{ToxiGuard}}


\title{Toxicity in Open Source:\\Does It Hit Gaming Projects Differently?}

\author{
    Marvellous~Chukwukelu,
    Nimmi~Weeraddana,~\IEEEmembership{Member,~IEEE}
}

\IEEEtitleabstractindextext{%

\begin{abstract} Open-source software (OSS) projects rely on voluntary collaboration via issues, pull requests (PRs), and code reviews, which can also incubate toxic communication. 
Prior research suggests that open-source game development projects experience substantially higher levels of toxicity than non-gaming projects.
However, little is known about its targets, incubation period, and impact on developer retention across domains.

In this paper, we examine toxicity in issue and PR comments from 600 GitHub-based OSS projects (300 Gaming, 300 Non-gaming). We first characterize the targets of toxic language into six categories: internal contributors, oneself (self-deprecation), external parties or tools, gaming characters or contexts, code or artifacts, and other targets. 
Focusing on the contributor-directed subset, we find that toxicity appears in a greater proportion of Gaming projects (51.7\%) than Non-gaming projects (29.7\%), and project-level survival analysis shows significantly shorter incubation periods in Gaming projects at Medium and High PR-frequency levels. However, higher toxicity incidence does not consistently correspond to higher developer dropout: in Gaming projects, directly exposed developers exhibit slightly higher cumulative dropout than matched unexposed counterparts in the short term, though this gap diminishes over time. Cox proportional-hazards analysis further reveals that dropout risk varies significantly by project domain, developer tenure, and whether the first toxic comment occurs in an issue or PR opened by the targeted developer.
In particular, newcomers in Gaming projects who receive their first toxic comment in their own threads exhibit a 66\% higher estimated dropout hazard than their matched unexposed counterparts.
Motivated by these findings, we develop \tool{}, a Chrome extension for GitHub that raises awareness of potentially toxic language and suggests alternative wording for toxic comments before they are posted.
Our evaluation demonstrates the feasibility of providing such feedback with a median processing delay of less than five seconds.
Overall, this study highlights the importance of early toxicity prevention and targeted support for vulnerable contributors to foster healthier OSS communities.
\end{abstract}


}

\maketitle

\IEEEdisplaynontitleabstractindextext

\newcommand{\pipelineStep}[1]{%
    \par\medskip
    \noindent\textbf{#1}%
}

\input{intro.tex}








\input{related/background}

\input{methods/methods.tex}


\input{results/results.tex}

\input{tool/tool}


\input{discussion}


\input{ttv}


\section{Conclusion}
\label{sec:conclusion}
This paper examines the incubation of toxicity in OSS and its association with developer dropout across 600 projects (300 Gaming and 300 Non-gaming).
Our findings show that toxicity is observed in a greater proportion of Gaming projects and incubates earlier, particularly in projects with high PR frequency.
In Gaming projects, directly exposed newcomers exhibit a significantly higher dropout hazard than their matched unexposed counterparts, with the highest estimated hazard ratio observed among newcomers who receive their first toxic comment in their own threads.
Overall, our findings highlight the importance of early toxicity prevention in fostering healthier OSS communities. To this end, we introduce \tool, a browser extension for GitHub that raises awareness of potentially toxic language, and suggests rephrasing for potentially toxic comments.

\bibliographystyle{IEEEtran}
\bibliography{references}


%
%


\balance

\end{document}

%% file: intro.tex
\section{Introduction}
\label{sec:introduction}
Open-source software (OSS) is a key component of today's software ecosystem, with its development and maintenance sustained largely by voluntary contributions from a globally distributed community of developers~\cite{petraliaOpenSourceSoftware2025a}.
As OSS projects grow in size and complexity, contributors increasingly rely on public communication channels to keep track of tasks, such as through issue reports and pull requests (PRs) and comments discussing them, to coordinate development activities, share knowledge, and collaboratively solve problems across geographically distributed teams.

While these interactions are essential for collaboration, they may create opportunities for harmful or hostile behavior to emerge.
Prior work has identified a range of harmful communication practices in OSS communities, including incivility~\cite{ferreiraShutFkPhenomenon2021}, harassment~\cite{millerDidYouMiss2022a}, destructive criticism~\cite{gunawardenaDestructiveCriticismSoftware2022}, and other forms of degrading or dismissive commentary~\cite{ramanStressBurnoutOpen2020}.
To unify the variety of terminologies used to describe harmful communication, Wulczyn et al.~\cite{wulczynExMachinaPersonal2017} have adopted the term \textit{toxicity}---communication that is rude, disrespectful, or unreasonable and likely to discourage participation.

Several studies have acknowledged the presence of toxic behavior within open-source developer communities, and shown how toxicity often manifests in subtle forms, such as attacks on perceived competence, besides targeted insults~\cite{millerDidYouMiss2022a,sarkerLandscapeToxicityEmpirical2025a}.
Understanding how exposure to targeted toxic interactions influences developers’ future contributions is essential for assessing whether toxicity merely reflects a temporary tension in communication or constitutes a structural risk to the sustainability of open-source contributions.

Certain open-source communities, such as game development communities, extend beyond traditional developer-centric settings by attracting contributors from diverse backgrounds, including developers, artists, and players~\cite{marsad2026msrdata,pascarella2018video,weeraddana2025crash,washburn2016went}. Such heterogeneity introduces varying expertise, expectations, and communication norms, potentially shaping how developers interact within these communities.\footnote{\href{https://fraserdove.com/insights/challenges-of-diversity-in-the-workplace/}{https://fraserdove.com/insights/challenges-of-diversity-in-the-workplace/}}
Prior work by Sarker et al.~\cite{sarkerLandscapeToxicityEmpirical2025a} reports that open-source game repositories exhibit substantially higher levels of perceived toxic discussions compared to non-gaming repositories. 

Despite evidence that toxicity may be more prevalent in open-source game repositories, our understanding of whom or what toxic language targets in these communities remains limited. Furthermore, little is known about how toxicity incubates over time, how exposure to targeted toxic interactions relates to developer engagement and dropout, and whether these relationships differ between gaming and non-gaming OSS projects.
Such an understanding is essential for identifying when interventions are needed and which contributors may require additional support to sustain their participation.
To this end, our study examines toxicity across 600 GitHub projects, comprising 300 open-source game development projects and 300 non-gaming OSS projects. 
Specifically, we aim to answer the following research questions:
\vspace{0.1em}

\noindent\textbf{\RqOne}
\textbf{\textit{Motivation}.} Understanding when toxic interactions 
first emerge in OSS projects can help project maintainers determine  when preventive measures may be most effective, before toxic  communication becomes entrenched in their communities~\cite{raman2020stress}.
In this RQ, we examine the \textit{incubation period} of toxicity  in OSS projects to determine whether toxic interactions emerge early in a project's lifecycle or as the project grows.
We further investigate whether these temporal patterns differ 
between gaming and non-gaming projects.
\textbf{\textit{Results}.} Our project-level Kaplan--Meier  curve~\cite{kaplan1958nonparametric} reveals that toxic interactions are observed in a greater proportion of Gaming projects (51.7\%) than Non-gaming projects (29.7\%). Gaming projects also exhibit shorter toxicity incubation periods than Non-gaming projects with Medium and High PR-frequency levels, with statistically significant differences between the two domains. For example, within the first year, 40.0\% of High-PR-frequency Gaming projects are estimated to experience their first toxic interaction, compared with 19.0\% and 17.0\% of Medium- and Low-PR-frequency Gaming projects, respectively. This observation is less pronounced in Non-gaming projects, where the corresponding estimates are 15.0\%, 10.0\%, and 9.0\%. These findings highlight the importance of establishing clear communication norms and proactive moderation practices early in a project's lifecycle, particularly in Gaming projects with high PR activity.
\vspace{0.1em}

\noindent\textbf{\RqTwo}
\textbf{\textit{Motivation}.} Open-source projects rely heavily on voluntary contributions, making contributor retention essential to their long-term sustainability~\cite{calefato2022will,lin2017developer}. Toxic interactions may contribute to contributor dropout, potentially threatening project sustainability. Thus, we examine how long developers remain active in a project after being directly targeted by a toxic comment and whether retention patterns following such exposure differ between Gaming and Non-gaming projects. Understanding these patterns can help project maintainers identify potential retention risks associated with targeted toxicity and develop strategies to support long-term contributor engagement.
\textbf{\textit{Results}.} Our developer-level Kaplan--Meier  curve~\cite{kaplan1958nonparametric} reveals that, in Gaming projects, developers directly exposed to toxicity exhibit slightly higher dropout than their unexposed counterparts within the first three years, although this difference diminishes over time. Within 30 days, the estimated cumulative dropout is 17.5\% among exposed developers, compared with 13.2\% among unexposed developers. 
In Non-gaming projects, directly exposed developers show higher estimated retention than their  unexposed counterparts, although the smaller sample size and overlapping confidence intervals limit the conclusiveness of this finding. 
These findings highlight the importance of examining developer and project characteristics that may moderate the association between direct exposure to toxicity and developer dropout.
\vspace{0.2em}

\noindent\textbf{\RqThree}
\textbf{\textit{Motivation}.} Understanding the extent to which developer characteristics, project characteristics, and the context in which toxicity occurs moderate the association between direct exposure to toxicity and developer dropout can help identify particularly vulnerable contributors and inform targeted strategies for supporting them. 
Our findings from RQ2 suggest that developer retention following exposure varies by project domain and developer tenure, but do not quantify their moderating effects.
In RQ3, we investigate the extent to which the association between direct exposure to toxicity and developer dropout varies by newcomer status, project domain, and whether developers receive their first toxic comment in their own threads.
\textbf{\textit{Results}.} 
Using a Cox proportional-hazards model~\cite{cox1972regression}, we find that the exposure--dropout association differs significantly across all three characteristics.
In Gaming projects, directly exposed newcomers exhibit a significantly higher dropout hazard than their matched unexposed counterparts, whereas no statistically significant difference is observed among established developers. The exposure--dropout hazard ratio is higher when developers receive their first toxic comment in their own threads, with the highest estimated dropout hazard relative to matched unexposed counterparts observed among newcomers in Gaming projects.
\vspace{0.2em}

\noindent Overall, our findings reveal that the higher incidence of toxicity in Gaming projects does not consistently correspond to higher developer dropout. Rather, the association between direct exposure to toxicity and developer dropout varies by project domain, developer tenure, and the context in which toxicity occurs. These findings motivate early toxicity prevention and targeted support for vulnerable contributors. The main contributions of our study are:
\begin{itemize}
\item A curated longitudinal dataset of 600 open-source repositories, comprising 300 Gaming and 300 Non-gaming projects.\footnote{\label{fn:data}\href{https://doi.org/10.5281/zenodo.24890322}{https://doi.org/10.5281/zenodo.24890322}}
\item Two fine-tuned RoBERTa-based classifiers for detecting toxic language and determining whether it targets project contributors (Section~\ref{sec:des:td}), publicly available on Hugging Face.\footnote{\label{fn:hf}Toxic language classifier: \url{https://huggingface.co/quest-lab/oss-toxicity-roberta}
Contributor target classifier: \url{https://huggingface.co/quest-lab/oss-contributor-target-roberta}}
\item Project-level empirical evidence on the temporal emergence of contributor-directed toxicity across Gaming and Non-gaming projects (Section~\ref{sec:res:rq1}).
\item Developer-level empirical evidence on the association between direct exposure to toxicity and developer dropout, including how this association varies across project, developer, and exposure characteristics (Sections~\ref{sec:res:rq2} and~\ref{sec:res:rq3}).
\item \tool{},\footnote{\url{https://github.com/SEQuestLab/toxiguard}\label{fn:toxiguard}} a Chrome extension that raises awareness of potentially toxic language and suggests alternative paraphrasing before GitHub comments are posted, along with an evaluation of its processing overhead and suggestion quality (Section~\ref{sec:tool}).
\end{itemize}

%% file: related/background.tex
\section{Toxicity in Open-Source Communities}
\label{sec:background}
Toxicity can be defined as any communication that is generally rude, disrespectful, or unreasonable and likely to discourage participation~\cite{wulczynExMachinaPersonal2017}.
This framing emphasizes a potential barrier to contributor engagement, rather than focusing on specific linguistic features such as profanity alone. 
This section provides a background on toxicity and its impact on OSS projects as well as online gaming communities.

\noindent\textbf{Perceived Toxicity in OSS Communities}---Prior research has documented a range of communication practices observed in OSS communities that are perceived to be toxic and are barriers to contributor engagement, including 
incivility~\cite{ferreiraShutFkPhenomenon2021}, harassment~\cite{millerDidYouMiss2022a}, destructive criticism~\cite{gunawardenaDestructiveCriticismSoftware2022}, and dismissive commentary~\cite{ramanStressBurnoutOpen2020}. 
Such barriers reflect toxic interactions, and pose a threat to the long-term sustainability of OSS ecosystems. 

For example, Miller et al.~\cite{millerDidYouMiss2022a} conducted a qualitative analysis of discussions in software development communities to better understand the nature of toxic interactions. Through manual coding of developer conversations, they developed a taxonomy that captures domain-specific forms of toxicity, such as arrogance, entitlement, and persistent trolling. Their findings suggest that toxicity in software engineering contexts often manifests through subtler behaviours related to technical disagreements and collaboration dynamics, rather than the overt hate speech or profanity commonly observed on broader social media platforms such as \textit{Reddit} or \textit{X} (formerly \textit{Twitter}).
They further observed that toxic exchanges prolong code reviews and erode cooperative tone. 
Building on this, Qiu et al.~\cite{qiuDetectingInterpersonalConflict2022} examined \emph{interpersonal conflict} by combining textual and process-based signals (e.g., excessive pushback or delayed reviews) to link communication breakdowns with developer stress and turnover.  
Indeed, prior work had found evidence of normalization of toxicity in OSS platforms in general. 
Ferreira et al.~\cite{ferreiraShutFkPhenomenon2021} reported similar rationalizations in the 
Linux Kernel Mailing List, where maintainers defended abrasive feedback as ``necessary efficiency,'' 
illustrating how toxicity can be reframed as productivity in 
software development discourse. 

While prior work shows that toxicity threatens the sustainability of OSS communities, recent evidence indicates that game-related projects may experience substantially higher levels of toxicity than non-gaming projects. 
Sarker et al.~\cite{sarkerLandscapeToxicityEmpirical2025a} found that project type and governance structures strongly influence toxicity patterns, with \emph{game-related} projects exhibiting toxicity rates approximately seven times those of non-gaming projects. 
However, little is known about when toxicity first emerges, how direct and targeted exposure to toxic interactions relates to contributor disengagement, or whether these patterns differ between gaming and non-gaming OSS projects. 
To address this gap, we examine toxicity longitudinally across open-source game development and non-gaming projects, linking toxic interactions with developer retention over time and comparing how these relationships vary across project~domains.

\begin{figure*}[t]
  \centering
  \includegraphics[width=0.75\linewidth]{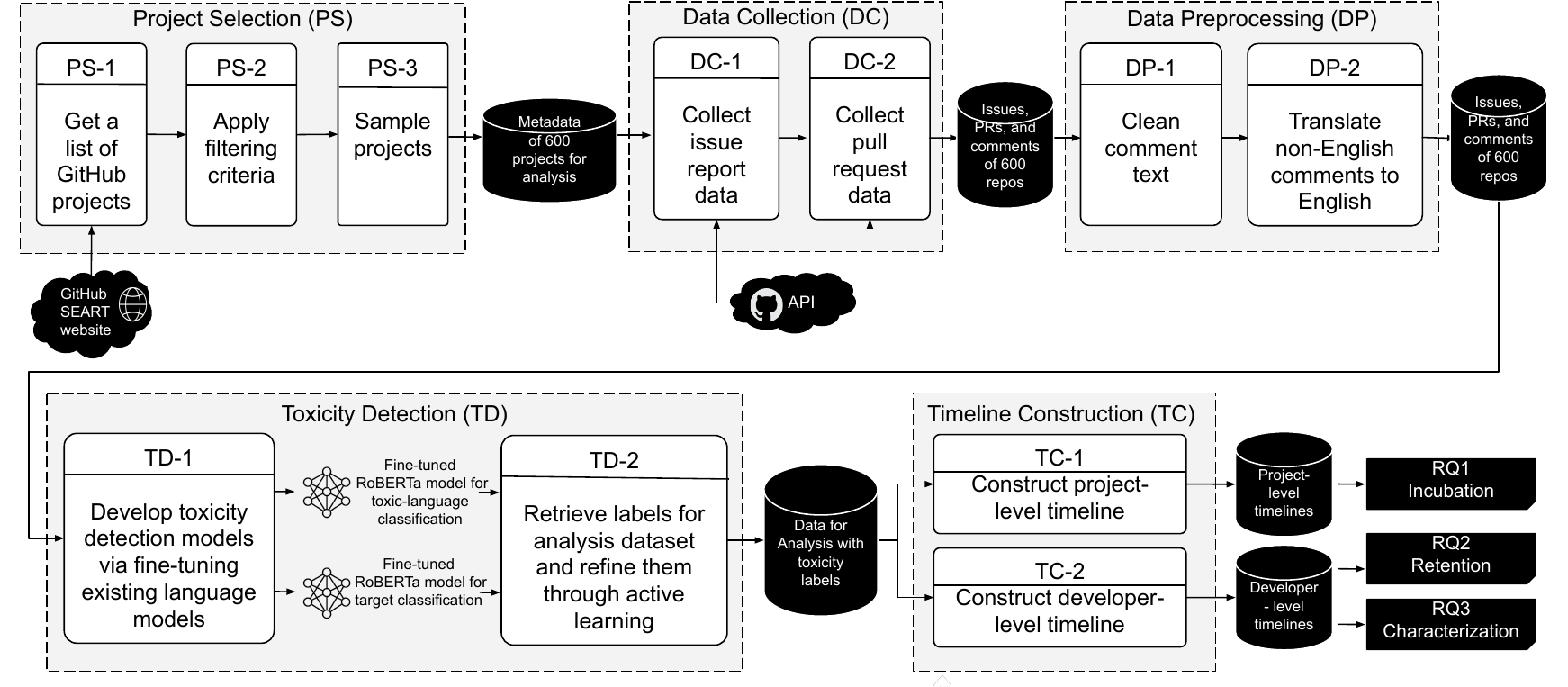}
  \caption{Overview of our study design.}
  \label{fig:pipeline}
\end{figure*}

\noindent\textbf{Perceived Toxicity in Online Gaming Communities}---Beyond game development communities, online gaming environments also exhibit substantial levels of toxicity~\cite{beresDontYouKnow2021a}. Studies further highlight the normalization of such behavior, which reduces reporting and increases disengagement, particularly among marginalized participants.
For example, Blackburn and Kwak~\cite{blackburnSTFUNOOBPredicting2014} and 
Kwak et al.~\cite{kwakExploringCyberbullyingOther2015} analyzed millions of multiplayer match logs 
and chat messages to uncover the behavioural triggers of abuse. 
They found that competition intensity and anonymity encouraged recurring toxic interactions, making verbal aggression an expected byproduct of high-pressure digital environments such as gaming lobbies.  
Beres et al.~\cite{beresDontYouKnow2021a} extended the earlier analysis~\cite{blackburnSTFUNOOBPredicting2014,kwakExploringCyberbullyingOther2015} by asking why such behaviour endures. 
Using surveys and thematic analysis of player interactions, they  identified two reinforcing psychological mechanisms: 
\emph{moral disengagement}~\cite{banduraMoralDisengagementPerpetration1999}, in which individuals 
rationalize harmful actions as acceptable, and the 
\emph{online disinhibition effect}~\cite{sulerOnlineDisinhibitionEffect2004}, where anonymity and 
invisibility reduce social restraint.  
In this study, we shift the focus from players to developers by examining how toxicity manifests in open-source game development communities and how direct exposure to toxic interactions relates to developer~retention.

%% file: methods/methods.tex
\section{Study Design}
\label{sec:methodology}
In this section, we describe the design of our study, which consists of five main phases: project selection (PS), data collection (DC), data preprocessing (DP), toxicity detection (TD), and contributor activity timeline construction (TC). Figure~\ref{fig:pipeline} provides an overview.

\subsection{(PS) Project Selection}
\label{sec:des:ps}
To understand how toxicity manifests in OSS projects, we first identify projects with a meaningful development history. Figure~\ref{fig:pipeline} (PS) provides an overview of the project selection process, which we describe in detail below.

\subsubsection*{(PS-1) Get a list of GitHub projects}
\phantomsection
\label{sec:des:ps:ps1}
We use the \textsc{Seart} tool~\cite{dabic2021sampling} to query for projects on GitHub that meet the basic inclusion criteria of having more than ten commits~\cite{weeraddana2024dependency}. 
This results in 1,893,944 projects, along with metadata such as the number of issue reports, the number of PRs, programming languages, and declared topics (e.g., \texttt{game}, \texttt{web}, etc.).

\subsubsection*{(PS-2) Apply filtering criteria}
\phantomsection
\label{sec:des:ps:ps2}
GitHub hosts many inactive, personal, or minimally collaborative repositories, limiting their representativeness of real-world software projects~\cite{kalliamvakouIndepthStudyPromises2016}. Following prior work~\cite{sarkerLandscapeToxicityEmpirical2025a}, we filter the initial 1,893,944 repositories to include only publicly available, open-source, non-fork repositories with at least ten contributors, ten pull requests, and ten stars, created between January 1, 2010 and April 30, 2024. This yields 130,251 repositories. We then resolve renamed or transferred repositories using the GitHub API and remove inactive, unavailable, and duplicate repositories, yielding 109,463 repositories. Finally, we reapply the filtering criteria using updated metadata and restrict the dataset to repositories primarily written in C++, C\#, Python, JavaScript, or TypeScript, yielding 58,017 repositories for classification and sampling.

\subsubsection*{(PS-3) Sample projects}
\phantomsection
\label{sec:des:ps:ps3} 
We first classify the projects retained after PS-2 as either gaming or non-gaming projects. We identify gaming projects based on repository topics or descriptions containing game-related terms, including \texttt{game}, \texttt{games}, \texttt{gaming}, \texttt{game-development}, \texttt{gamedev}, and \texttt{game-dev}, resulting in 1,013 gaming projects. To reduce the risk of misclassifying gaming projects as non-gaming, we exclude 677 of the remaining projects whose names, descriptions, topics, labels, or homepages contain other game-related terms (e.g., \texttt{unity}, \texttt{godot}, \texttt{pygame}, and \texttt{rpg}). The remaining 56,327 projects are classified as non-gaming.

Within each domain (gaming and non-gaming), we adopt a stratified sampling strategy following Sarker et al.~\cite{sarkerLandscapeToxicityEmpirical2025a} to ensure representation across different levels of development activity. We measure activity levels using \textit{monthly} \textit{PR Frequency}, defined as the average number of PRs submitted per month over a project's observed lifespan. We use PR frequency rather than commit frequency because some projects use GitHub primarily as a mirror while conducting development activities on other platforms. Following Sarker et al.~\cite{sarkerLandscapeToxicityEmpirical2025a}, we use the 75th and 90th percentiles of PR frequency, calculated separately for gaming and non-gaming projects, to define three activity~levels:
\begin{itemize}
  \setlength{\leftskip}{-1em}     
  \setlength{\itemindent}{0em}    
  \setlength\itemsep{0em}      
  \setlength\parskip{0pt}      
  \setlength\parsep{0pt} 
    \item \textbf{Low PR Frequency (PRF-L):} Projects below the 75th percentile of monthly PR frequency within their respective~domain.
    \item \textbf{Medium PR Frequency (PRF-M):} Projects between the 75th and 90th percentiles of monthly PR frequency within their respective domain.
    \item \textbf{High PR Frequency (PRF-H):} Projects above the 90th percentile of monthly PR frequency within their respective~domain.
\end{itemize}

This classification yields 759 PRF-L, 152 PRF-M, and 102 PRF-H gaming projects, and 42,245 PRF-L, 8,449 PRF-M, and 5,633 PRF-H non-gaming projects. We then randomly select an equal number of projects from each activity level within each domain. Given that the smallest stratum contains 102 PRF-H gaming projects, we select 100 projects per PRF level within each domain, resulting in a final sample of 600 projects: 300 gaming and 300 non-gaming projects.

\subsection{(DC) Data Collection}
\label{sec:des:dc}
For the 600 projects selected, we collect development activity data, including issue reports and PRs. Figure~\ref{fig:pipeline} (DC) provides an overview of this process.

\subsubsection*{(DC-1) Collect issue report data}
\phantomsection
\label{sec:des:dc:dc1}
For each issue in a project, we use a custom Python-based mining pipeline that accesses the GitHub REST API through the PyGitHub library~\cite{jacquesPygithub2025} to collect its identifier, author, issue creation and closing timestamps (if available), and state (open or closed). We also collect all associated discussion comments, including their text, commenter identities, and timestamps. 
By the end of this step, we collect 1,791,694 discussion comments across 567,067 issue reports.



\subsubsection*{(DC-2) Collect PR data}
\phantomsection
\label{sec:des:dc:dc2}
For each PR in a project, we extend our data collection pipeline to collect its identifier, author, creation and merge timestamps, and state (open, closed, or merged). We also collect all discussion comments associated with the PR conversation thread, including comment bodies, commenter identities, and timestamps. 
By the end of this step, we collect 2,000,839 discussion comments across 1,017,529 PRs from the 600 selected projects.

\subsection{(DP) Data Preprocessing}
\label{sec:des:dp}

We preprocess the issue and PR comments, as discussed in the steps below, to prepare them for toxicity detection (Section~\ref{sec:des:td}) and for timeline construction (Section~\ref{sec:des:tc}).

\subsubsection*{(DP-1) Clean comment text}
\phantomsection
\label{sec:des:dp:dp1}
We clean the comment text. First, we remove quoted content, which was not written by the commenter. For example, a comment in issue \#1358 of the \texttt{godotengine/godot} repository quotes an earlier comment in its entirety, including that comment's code snippet and a GitHub link. After cleaning, only the commenter's own sentence remains: ``it's usually a hardware thing with keyboards.'' We also remove code snippets and URLs, replace @-mentions and email addresses with a placeholder token, and discard comments generated by automated accounts (bots). These steps reduce content that is irrelevant to interpersonal communication and could otherwise affect toxicity classification. Finally, we exclude comments that are empty after cleaning (e.g., comments that contain only quoted text or source code). 

\subsubsection*{(DP-2) Identify languages and translate comments to English}
Since GitHub discussions may contain comments in languages other than English, we identify the language of each cleaned comment and translate non-English comments into English.
To identify the language, we use \textsc{GlotLID}~\cite{kargaran2023glotlid}, a language identification model, because of its broad language coverage (1,665 languages), including low-resource languages, and its demonstrated performance. In particular, Kargaran et al.~\cite{kargaran2023glotlid} report that \textsc{GlotLID} outperforms four established baselines (e.g., CLD3, fastText-176, and \textsc{OpenLID}) when balancing F1-score and false-positive rate. Its computational efficiency also makes it suitable for processing our large corpus of GitHub comments. 

Of the non-empty comments, 85.5\% are identified as English. We translate comments identified as one of 43 frequently occurring non-English languages (e.g., Chinese, Russian, French, and Japanese) into English using NLLB-200 (3.3B)~\cite{costa2022no}, resulting in 109,126 translated comments. 
For subsequent toxicity detection, we use the translated text when available and the cleaned text otherwise.

\subsection{(TD) Toxicity Detection}
\label{sec:des:td}

This section describes the development and evaluation of our
toxicity detection pipeline using a sample of comments collected
from our 600 projects. We then apply the pipeline to identify
potentially toxic comments in the entire dataset.
Figure~\ref{fig:pipeline} (TD) provides an overview of this~pipeline.

\subsubsection*{(TD-1) Develop toxicity detection models via fine-tuning existing language models}
Our goal is to identify toxic language in issue discussions and PR conversation threads, particularly comments targeting project contributors. We exclude inline PR review comments, as these primarily focus on evaluating code changes and may contain direct or critical feedback that does not necessarily constitute interpersonal toxicity~\cite{millerDidYouMiss2022a}. While several existing approaches support toxicity detection in software development discussions, they do not directly meet the requirements of our study:

\begin{itemize}
  \setlength{\leftskip}{-1em}     
  \setlength{\itemindent}{0em}    
  \setlength\itemsep{0em}      
  \setlength\parskip{0pt}      
  \setlength\parsep{0pt} 
    \item \textbf{\textsc{ToxiCR}~\cite{sarkerIdentificationMitigationToxic2023,sarker2023automated}:} A toxicity detection tool specifically developed for code review comments. Since we focus on issue discussions and PR conversation threads rather than inline code reviews, \textsc{ToxiCR}'s intended communication context differs from ours.

    \item \textbf{Mishra et al.~\cite{mishra2024exploring}:} Evaluated zero-shot ChatGPT-based toxicity detection on GitHub issue comments. Although their approach achieved high recall, its relatively low precision indicates that relying solely on LLM predictions produces substantial false positives. 

    \item \textbf{Rahman et al.~\cite{rahman2026lowcost}:} Proposed a human-in-the-loop approach combining LLM predictions with selective human review to identify toxicity in GitHub issue and PR conversations. However, their approach produces conversation-level toxicity labels rather than identifying which individual comments are toxic and whether they target project contributors. Comment-level distinction is necessary for reconstructing developer-specific exposure timelines.
\end{itemize}

In this study, we develop a multi-stage pipeline that extends existing approaches to address the specific requirements of our study. Our pipeline begins with researcher annotations to construct a labelled training dataset (TD-1-1), which is then used to fine-tune two RoBERTa-based classifiers (TD-1-2): one for detecting toxic language and another for identifying whether the toxicity targets a project contributor. These classifiers are subsequently applied to the entire dataset and refined through active learning (TD-2), with additional researcher annotations used to retrain them. We describe each step below.

\phantomsection
\label{sec:des:td:tdp2}
\pipelineStep{(TD-1-1) Create ground truths.}
To construct a labelled training dataset, we first need to obtain a sample of comments for manual annotation. 
However, prior work has reported that only 6 out of every 1,000 GitHub issues contain toxicity~\cite{mishra2024exploring}, suggesting that random sampling may yield relatively few toxic examples.
To increase the likelihood of obtaining toxic examples, we use a large language model (LLM), GPT-5 Nano,\footnote{\url{https://developers.openai.com/api/docs/models/gpt-5-nano}} to perform an initial screening of comments in our dataset for potentially toxic language.
We leverage the relatively low precision (0.49) of LLM-based toxicity detection reported in prior work~\cite{mishra2024exploring}, as the comments identified as toxic are likely to contain both genuinely toxic comments and non-toxic comments.
By manually annotating these comments, we obtain both positive and negative ground truth examples for our training dataset.
Below, we describe the steps involved in this process.

\textbf{LLM inference:} For each comment, we provide its text to the LLM and ask it to determine whether it contains toxic language. The prompt used for this screening is available in our replication package (\texttt{Prompt-TD-1-1}). The LLM returns a binary classification, where \texttt{1} indicates potentially toxic language and \texttt{0} indicates non-toxic language. This screening yields 6,588 potentially toxic comments spanning 64 projects that are candidates for manual annotation. At this point, we stop further LLM screening, as the identified candidates already constitute a substantial sample for manual annotation and subsequent classifier fine-tuning. 

\textbf{Manually annotating comments that are inferred as toxic by the LLM:} Our annotation of toxic comments builds on the definition of toxicity introduced by Wulczyn et al.~\cite{wulczynExMachinaPersonal2017}, which characterizes toxic communication as rude, disrespectful, or unreasonable language that may discourage participation. 
We operationalize this definition using two annotation dimensions: \textit{toxic language}, which indicates whether a comment contains toxic language, and \textit{target}, which identifies who or what the toxic language is directed at.
We leverage this distinction because the presence of toxic language does not necessarily indicate that it targets a project contributor.
For the \textit{toxic language} dimension, we begin the manual annotation process with two annotators independently labelling a sample of 400 comments from the 6,588 comments. 
Each annotator assigns a binary label (\textit{Toxic} or \textit{Non-toxic}) indicating whether a comment contains toxic language. Comments that express a negative sentiment~\cite{ahmed2017senticr} or technical disagreement are not considered toxic. Similarly, profanity alone is insufficient when it merely expresses frustration rather than contempt or an attack. We assess inter-annotator agreement using Cohen's kappa~\cite{cohen1960kappa} ($\kappa = 0.656$), indicating substantial agreement between the annotators~\cite{landis1977measurement}. Disagreements are subsequently resolved through discussion, resulting in the final ground-truth data containing 175 toxic and 225 non-toxic comments.

\textbf{Manually annotating the target of toxic comments:} 
For the ground-truth toxic comments (175 cases), the two annotators independently open-code who or what the toxic language targets. 
After completing the initial annotation, the annotators compare and consolidate their codes, merging similar targets and separating distinct ones to develop a set of target categories. 
This distinction is important for our study because toxicity directed at project contributors represents targeted interpersonal exposure and is therefore particularly relevant to our subsequent analyses of developer participation and dropout. 
Table~\ref{tab:target_annotation} presents the six target categories that emerge from this process: \textit{Contributor within project} constitutes the category of comments that are \textit{targeted at contributors}, while \textit{Code/Artifact}, \textit{External party/tool}, \textit{Gaming character/context}, \textit{Self-deprecating}, and \textit{Other} constitute the categories of comments that are \textit{directed at non-contributor targets}.
Accordingly, of the 175 ground-truth toxic comments, 86 are deemed to target contributors within the project, while the remaining 89 are not.

\textbf{Continue annotating the remaining candidate comments:} Based on the annotation guidelines for toxic language classification and target categories established through these initial coding sessions, the first author continues to annotate the remaining 6,188 comments, assigning a binary toxic-language label (\textit{Toxic} or \textit{Non-toxic}) to each comment and, for those that are labelled as toxic, identifying the corresponding target category (\textit{targeted at contributors} or \textit{targeted at non-contributor targets}).
The resulting manually labelled dataset (6,588 comments) contains 2,715 comments labelled as containing toxic language and 3,873 labelled as non-toxic. Among the comments labelled as toxic, 1,435 target a contributor within the project, while 1,280 target one of the remaining five categories.

\begin{table}[t]
\centering
\caption{Target annotation scheme and its mapping to the binary contributor target classification.}
\label{tab:target_annotation}
\footnotesize
\setlength{\tabcolsep}{4pt}

\renewcommand{\tabularxcolumn}[1]{>{\raggedright\arraybackslash}m{#1}}

\begin{tabularx}{\columnwidth}{@{}cX@{}}
\toprule
& \textbf{Target annotation} \\
\midrule

\rotatebox[origin=c]{90}{\textbf{Contributor}}
&
\textbf{Contributor within project:}
Toxicity directed at a participant in the current project, including attacks on their competence, behaviour, motives, judgment, effort, or contribution.
\textit{Example: ``you don't understand this.''}
\\

\midrule

\multirow[c]{15}{*}{\rotatebox[origin=c]{90}{\textbf{Non-Contributor}}}
&
\textbf{Code/Artifact:}
Toxicity directed at project artifacts such as code, PRs, issues, commits, documentation, implementations, tests, or designs.
\textit{Example: ``this code is garbage.''}
\\
\cmidrule(l){2-2}

&
\textbf{External party/tool:}
Toxicity directed at a person, organization, tool, framework, API, platform, library, or upstream project outside the current project.
\textit{Example: ``this framework is stupid.''}
\\
\cmidrule(l){2-2}

&
\textbf{Gaming character/context:}
Toxicity directed at in-game entities or gameplay-related concepts, such as characters, factions, ships, weapons, mechanics, or balance decisions.
\textit{Example: ``this ship is trash.''}
\\
\cmidrule(l){2-2}

&
\textbf{Self-deprecating:}
Toxicity directed by the author toward themselves or their own work.
\textit{Example: ``I'm an idiot.''}
\\
\cmidrule(l){2-2}

&
\textbf{Other:}
Toxicity directed at vague, general, hypothetical, or otherwise uncategorized targets that do not fit the preceding categories.
\textit{Example: ``users are too stupid to understand this.''}
\\

\bottomrule
\end{tabularx}
\end{table}

\phantomsection
\label{sec:des:td:cd}
\pipelineStep{(TD-1-2) Fine-tune two language models based on our annotated datasets.}
Using the manually labelled ground truths constructed in TD-1-1, we independently fine-tune two pretrained RoBERTa-base models~\cite{liu2019roberta}\footnote{\url{https://huggingface.co/FacebookAI/roberta-base}} for two distinct tasks: (i) identifying whether a comment's language is \textit{Toxic} or \textit{Non-toxic} and (ii) determining whether the toxic language is \textit{targeted at contributors} or \textit{directed at non-contributor targets}.
We adopt RoBERTa because of its adaptability to text classification tasks using task-specific labelled data.
Below, we describe the fine-tuning process.

\textbf{Fine-tune a RoBERTa model for toxic-language classification:}
We divide the manually labelled comments into training (70\%), validation (15\%), and test (15\%) sets.
We fine-tune a RoBERTa model using the training set and evaluate different classification thresholds on the validation set using precision, recall, and F1-score.
Because the classifier serves as an initial screening stage rather than making the final toxicity decision, we select a classification threshold of 0.35, slightly below the conventional threshold of 0.50, to favour recall while retaining reasonable precision.
On the held-out test set, the classifier achieves a precision of 0.709, recall of 0.791, and F1-score of 0.748, as shown in Table~\ref{tab:classifier_performance}.

\textbf{Fine-tune a RoBERTa model for target classification:}
From each of the training, validation, and test sets described above, we retain only comments with a ground-truth label of \textit{Toxic}.
Using the resulting training set, we separately fine-tune a second RoBERTa model to classify whether a toxic comment targets a contributor within the project.
We evaluate the classifier on the corresponding validation set and retain the conventional classification threshold of 0.50.
On the held-out test set, it achieves a precision of 0.845, recall of 0.826, and F1-score of 0.835, as shown in Table~\ref{tab:classifier_performance}.

At prediction time, these two classifiers operate sequentially: the toxic-language classifier first scores each comment, and comments with a toxicity score of at least 0.35 are passed to the contributor-target classifier, which determines whether the toxicity is directed at a project contributor.
We further retrain the toxic-language classifier through active learning in TD-2 to improve its performance.
In contrast, we do not further retrain the contributor-target classifier, as it already demonstrates strong performance on the held-out test set.


\begin{table}[t]
\centering
\caption{Performance of the fine-tuned classifiers on the validation and held-out test sets.}
\label{tab:classifier_performance}
\footnotesize
\setlength{\tabcolsep}{3pt}
\begin{tabular}{lcccc}
\toprule
& \multicolumn{2}{c}{\textbf{Toxic Language}}
& \multicolumn{2}{c}{\textbf{Contributor Target}} \\
\cmidrule(lr){2-3}
\cmidrule(lr){4-5}
\textbf{Metric}
& \textbf{Val.} & \textbf{Test}
& \textbf{Val.} & \textbf{Test} \\
\midrule
Threshold & 0.35 & 0.35 & 0.50 & 0.50 \\
Precision & 0.675 & 0.709 & 0.840 & 0.845 \\
Recall    & 0.796 & 0.791 & 0.852 & 0.826 \\
F1-score  & 0.731 & 0.748 & 0.846 & 0.835 \\
\bottomrule
\end{tabular}
\end{table}

\begin{table}[t]
\centering
\caption{Sampling strategy used for active learning.}
\label{tab:active_learning_sampling}
\footnotesize
\setlength{\tabcolsep}{4pt}
\begin{tabularx}{\columnwidth}{@{}l X@{}}
\toprule
\textbf{Score band} & \textbf{Purpose} \\
\midrule
$<0.20$ &
\textbf{Low-score} controls used to examine comments that the model considers clearly non-toxic. \\

$0.20 \text{ --}<0.35$ &
\textbf{Lower-boundary} examples used to identify subtle toxic comments receiving relatively low toxicity scores. \\

$0.35 \text{ --}<0.50$ &
\textbf{Primary decision-boundary} examples and the main focus for classifier refinement. \\

$0.50 \text{ --}<0.70$ &
\textbf{Upper-boundary} examples that are likely toxic but remain sufficiently close to the decision boundary to be informative. \\

$\geq0.70$ &
\textbf{High-confidence} toxic candidates used to maintain coverage of the toxic class. \\
\bottomrule
\end{tabularx}
\end{table}

\subsubsection*{(TD-2) Retrieve toxic-language labels for the entire dataset and refine them through active learning}
\phantomsection
\label{sec:des:td:al}

Because our initial toxic-language classifier prioritizes recall, its precision remains relatively low (0.709 on the held-out test set), indicating that its predictions include false positives while some toxic comments may still be missed. To reduce these classification errors, we integrate active learning into our annotation pipeline.
Active learning allows us to select informative comments for manual annotation and use the resulting labels to further refine the toxic-language classifier. Below, we describe the steps involved.

We first obtain predicted labels and toxicity probabilities for all 3.5 million comments in our dataset, excluding those in our original training, validation, and test splits. 
We then sample 4,600 comments through stratified sampling across five predefined toxicity-probability bands (Table~\ref{tab:active_learning_sampling}). 
In this stratification, we allocate the largest proportion of the sample to very-low-score comments (2,500) to identify potential false negatives to which the classifier assigns low toxicity probabilities. 
The remaining 2,100 comments are distributed across the lower-boundary (300), main-boundary (500), upper-boundary (400), and high-score (900) bands to capture uncertain predictions and high-confidence toxic candidates. 
We use reservoir sampling~\cite{vitter1985random} independently within each score band to efficiently select comments, ensuring uniform random selection within each stratum.

An annotator assigns a binary label (i.e., \textit{Toxic} or \textit{Non-toxic}) to each comment in our stratified sample.
The newly annotated comments are then used to further fine-tune the toxic-language classifier.
Table~\ref{tab:classifier_performance_alr1} summarizes the  classifier's performance after this active-learning round.\footnote{After the active-learning round, we assessed the sensitivity of the toxicity classifier to the decision threshold by evaluating it at thresholds from 0.20 to 0.50 (in steps of 0.05) around our chosen threshold of 0.35. Performance on the test set remained stable across this range (precision 0.82--0.84, recall 0.56--0.61, F1 0.67--0.70), with no metric changing by more than 0.025 from its value at 0.35; we therefore use a threshold of 0.35.}
Accordingly, the refined classifier achieves a precision of 0.840 on the held-out test set, compared with 0.709 for the initial classifier. However, recall decreases from 0.791 to 0.582, and the F1-score decreases from 0.748 to 0.688.
We stop after one round of active learning, as further refinement is not pursued in this study.
This refined toxic-language classifier and the initial contributor-target classifier (TD-1-2) are then applied sequentially to the entire dataset. The first classifier identifies potentially toxic comments, which are subsequently passed to the second classifier to determine whether the toxicity targets a project contributor. 
This process identifies 5,539 comments containing contributor-directed toxicity in our dataset.
These predictions are then used in the subsequent timeline construction stage.

\textbf{Model reuse.}
To facilitate the reuse of our toxicity detection models in future 
research and support their integration into lightweight browser-based 
tools, we make both classifiers publicly available through Hugging Face.\textsuperscript{\ref{fn:hf}} To reduce their storage requirements and computational overhead, we convert both models to ONNX format and apply 8-bit quantization~\cite{hasanpour2025survey}, reducing the size of each model from approximately 499\,MB to 125\,MB (a 75\% reduction). The quantized models can be executed locally on CPUs, including within web browsers, without requiring dedicated GPU resources or incurring external inference costs. To assess the impact of quantization, we compare the performance of the quantized toxic-language classifier against that of the original model (Table~\ref{tab:classifier_performance_alr1}). The quantized classifier achieves comparable F1-scores on the validation (0.700 vs.\ 0.698) and test (0.689 vs.\ 0.688) sets, with identical classification decisions for 98.0\% and 97.2\% of comments, respectively.

\begin{table}[t]
\centering
\caption{Performance of the toxic-language classifier after the first active-learning round.}
\label{tab:classifier_performance_alr1}
\footnotesize
\setlength{\tabcolsep}{5pt}
\begin{tabular}{lcc}
\toprule
\textbf{Metric} & \textbf{Validation} & \textbf{Test} \\
\midrule
Precision & 0.809 & 0.840 \\
Recall    & 0.614 & 0.582 \\
F1-score  & 0.698 & 0.688 \\
\bottomrule
\end{tabular}
\end{table}

\subsection{(TC) Timeline Construction} 
\label{sec:des:tc}

To address our research questions, we construct two complementary timelines to perform survival analyses: one at the project level to model the temporal emergence of toxicity and one at the developer level to model contributor retention following direct exposure to toxic interactions. See Figure~\ref{fig:pipeline} (TC) for an overview.

\begin{table}[t]
\centering
\caption{Example of project-level timelines.}
\label{tab:project-level-sample-timeline}
\begin{tabular}{lcccr}
\toprule
Project & Creation & First Toxicity & Event & Time- \\
 & Date & Exposure &  & to-Event \\
\midrule
A & 2018/03/14 & 2021/07/02 & 1 & 1,206 \\
B & 2018/09/25 & --         & 0 & 2,774 \\
C & 2019/11/08 & 2020/12/19 & 1 & 407  \\
D & 2017/05/30 & --         & 0 & 3,257 \\
\bottomrule
\multicolumn{5}{l}{\footnotesize 1 = Toxicity observed; 0 = Right-censored at 2026/04/30}
\end{tabular}
\end{table}

\subsubsection*{(TC-1) Construct project-level timeline}
\phantomsection
\label{sec:des:tc:tc1}
For each project, we order all issue and PR discussion comments chronologically.
Then, we construct a timeline that begins at the project's creation date (as recorded in GitHub metadata) and ends at whichever of the following occurs first: (i) the first detected toxic comment in an issue or PR discussion targeted at project contributors (toxicity score $\geq 0.35$ and contributor-target score $\geq 0.50$) or (ii) the end of the observation window (2026/04/30).
For each project timeline, we derive two values: the event indicator (i.e., whether a contributor-directed toxic comment is detected) and the observed time (i.e., the number of days elapsed from the project's creation to the event or censoring).

If a contributor-targeted toxic comment is detected in a project, we set the event indicator to 1 and calculate the time to event as the number of days between the project's creation and the first such comment.
If no toxic comment that is contributor-targeted is observed within the observation window, the project is treated as right-censored (event = 0),\footnote{Right-censoring occurs when the event of interest has not occurred by the end of the observation window. The exact event time is unknown, but the observed time contributes partial information to the survival analysis.} and the time to event corresponds to the number of days between the project’s creation and the end of the observation period.
Table~\ref{tab:project-level-sample-timeline} shows a sample of data from this project-level dataset. Data items in this preview table are altered to protect any potential identities of developers.
For example, consider a project such as Project A in Table~\ref{tab:project-level-sample-timeline}, which was created on 2018/03/14. 
The first toxic comment appears on 2021/07/02, and thus, the time to the first toxic comment (i.e., time-to-event) is 1,206 days. In contrast, consider Project B, which was created on 2018/09/25 but has no observed toxic comment by our observation cutoff (2026/04/30). This project is therefore treated as right-censored at 2,774 days, meaning no contributor-directed toxicity was detected during the observation period.
We use this dataset to answer RQ1 in Section~\ref{sec:res:rq1}.

\input{methods/tc-2}

%% file: methods/tc-2.tex
\subsubsection*{(TC-2) Construct developer-level timeline}
\phantomsection
\label{sec:des:tc:tc2}

To investigate developer dropout following direct exposure to toxicity, we construct developer-level timelines for two groups: (i) developers directly targeted by toxic comments and (ii) for each such developer, a comparable unexposed counterpart, i.e., a developer who had not been directly exposed to toxicity at the same point in time but had a similar contribution history within the same project.
The first group allows us to examine developer retention following direct toxicity exposure, while the second serves as a comparison group to assess whether dropout patterns differ between exposed and unexposed developers.

We construct these timelines separately for each developer within a project, using the developer--project pair as our unit of analysis.
This allows us to examine developer dropout within the project where the exposure occurred, without assuming that a developer's participation follows the same pattern across different projects.
Below, we describe how we identify directly exposed developers and construct the timelines for each group.

\begin{figure}[t]
  \centering
  \includegraphics[width=\linewidth]{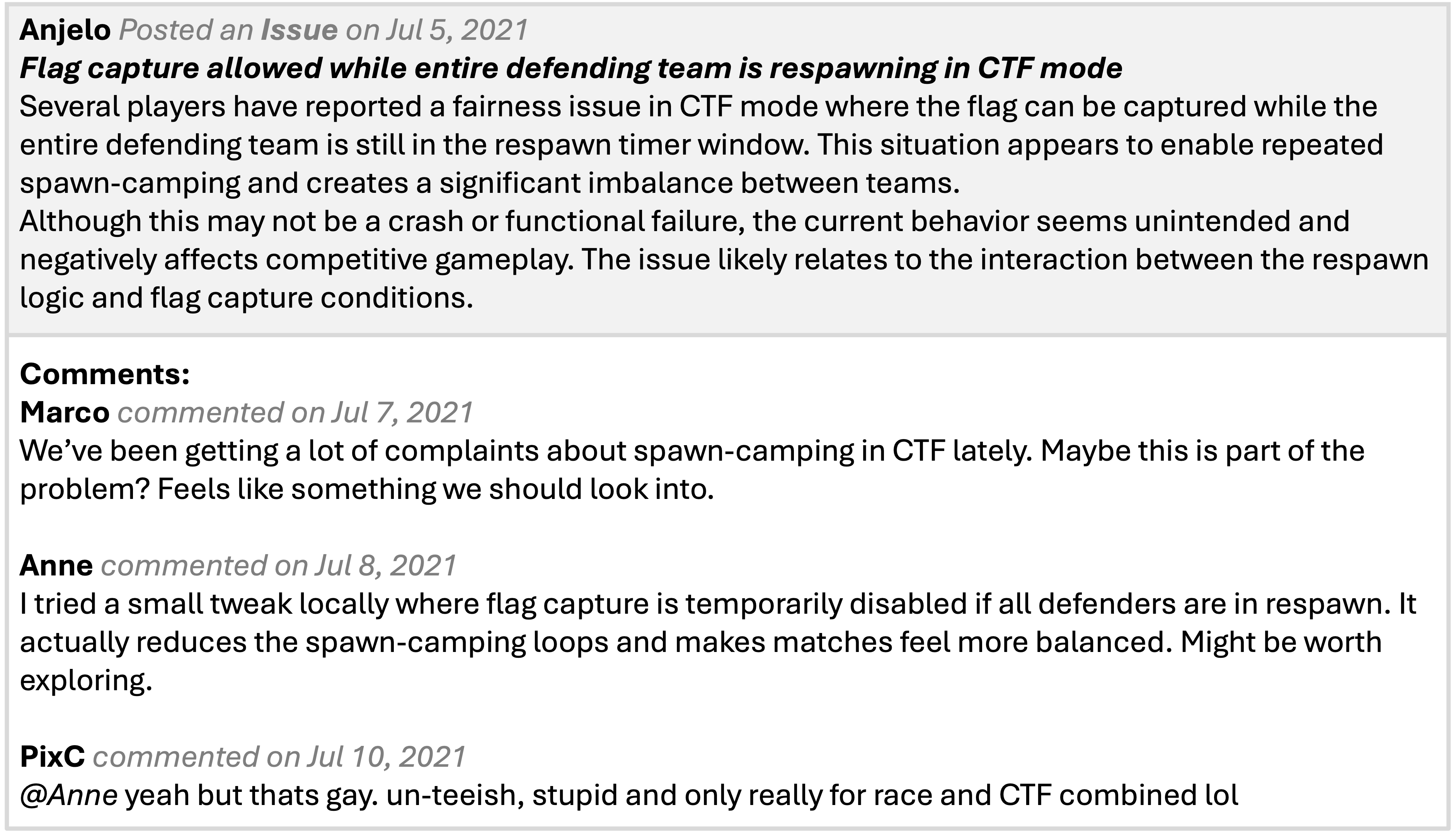}
  \caption{Example of Anne’s exposure to toxicity in Project A.}
  \label{fig:post}
\end{figure}

\phantomsection
\label{sec:des:tc2-1}
\pipelineStep{(TC-2-1) Construct timelines for directly exposed developers.}
Figure~\ref{fig:post} illustrates a synthetic example of an interaction among three developers: Marco, Anne, and PixC.
In this example, Marco discusses a gameplay concern, Anne proposes a potential solution, and PixC directs a toxic comment toward Anne.
While Anne is directly targeted (as she is explicitly mentioned) and thus directly exposed to toxicity, Marco may also be indirectly exposed by encountering the toxic interaction.
Since indirect exposure is difficult to reliably identify at scale, we focus on direct exposures, where a specific developer is referenced in the toxic comment and can be identified as the target of toxic language.

\textbf{Identify candidate direct targets:} To identify these exposures, we first extract potential target identities and supporting evidence from the original toxic comment text.
Specifically, we consider \texttt{@}-mentions, GitHub profile URLs, email addresses, full names, plain usernames, and quoted responses to earlier comments.
We then attempt to resolve these references to GitHub users using repository-participant information and stored user metadata.
Of the 5,498 toxic comments posted within the observation window, 2,486 contain references that can be resolved to GitHub users, yielding 3,106 distinct comment--user pairs (because some comments name several people).
We treat these resolved user identities as \textit{candidate direct targets}, since referencing a developer does not necessarily mean that the toxic language is directed at them.

\textbf{Refine candidate direct targets:} To determine whether the toxic language is directed at any of the identified candidates, we further prompt an LLM (GPT-5 Nano with structured JSON output; the prompt is available in our replication package: \texttt{Prompt-TC-2-1}) with the candidate identities and their supporting evidence.
For each comment containing at least one candidate identity, the LLM examines the comment alongside its preceding discussion context and the extracted target evidence.
Since the comment has already been classified as \textit{Toxic} and \textit{Targeted at contributors} (Section~\ref{sec:des:td}), the LLM only needs to identify which of the mentioned users are targeted by the toxic language.
We then use these identified users, excluding organization accounts, to construct direct toxicity-exposure events for the corresponding developer--project pairs.
Comments for which the LLM does not identify any target users are excluded from further developer-level analysis.
This process identifies 2,266 toxic comment--user pairs, representing direct toxicity exposures across 1,236 distinct developer--project pairs.
An annotator manually validates a sample of 120 cases and does not find any discrepancies.

\begin{table*}[t]
\centering
\caption{Example of developer-level timelines for time to dropout after first direct toxicity exposure.}
\label{tab:developer-level-sample-timeline}
\footnotesize
\resizebox{0.7\textwidth}{!}{%
\begin{tabular}{lccccr}
\toprule
Developer--Project &
First Contribution &
First Toxic Exposure &
Last Contribution &
Event &
Time-to-Event (days)  \\
\midrule
Anne--A & 2020/03/18 & 2021/06/01 & 2021/05/30 & 1 & 0 \\
Marco--A  & 2020/03/18 & 2021/07/10 & 2021/07/12 & 1 & 2   \\
Jon--A   & 2020/06/04 & 2021/08/15 & 2021/10/20 & 1 & 66   \\
Bob--B   & 2019/12/05 & 2023/12/15 & 2026/01/15 & 0 & 867  \\
Kemal--C & 2022/01/22 & 2023/11/10 & 2024/06/05 & 1 & 208  \\
\bottomrule
\multicolumn{6}{l}{Event = 1 indicates dropout; 0 = right-censored at 2026/04/30.}
\end{tabular}}
\end{table*}

For each directly exposed developer--project pair, we record the timestamps of the developer's first and last contributions to the project,\footnote{Developer contributions include issue creation, PR creation, issue comments, PR discussion comments, and review-related activity within the project.} as well as their first direct exposure to toxicity.
We define this first exposure as the \textit{index date} ($t=0$), marking the beginning of the developer's post-exposure timeline.
Table~\ref{tab:developer-level-sample-timeline} shows a few example timelines. These timelines also contain an event indicator and the time-to-event.

We define the event, i.e., developer dropout, as 180 consecutive days of inactivity following the last observed contribution.
If this inactivity period can be confirmed before the observation cutoff date (2026/04/30), we classify the developer--project pair as an observed dropout (event = 1), with the event time assigned to the last contribution.
Otherwise, the observation is treated as right-censored (event = 0).
Next, we compute the time-to-event based on the temporal relationship between the developer's last contribution and their first direct toxicity exposure (the index date), considering two cases.

\begin{itemize}
  \setlength{\leftskip}{-1.4em}     
  \setlength{\itemindent}{0em}    
  \setlength\itemsep{0em}      
  \setlength\parskip{0pt}      
  \setlength\parsep{0pt} 
    \item \textit{Case 1: Last contribution occurs before the index date.}
For some developers, the last observed contribution occurs before their first direct toxicity exposure.
We introduce a 30-day proximity window to distinguish recently active developers from those who had already been inactive for an extended period.
If the last contribution occurs within 30 days before the index date and dropout can subsequently be confirmed, we retain the developer--project pair and assign a time-to-event of zero.
For example, suppose Anne's (Table~\ref{tab:developer-level-sample-timeline}) last contribution to Project A occurs on 2021/05/30, and she is directly exposed to toxicity on 2021/06/01.
If Anne makes no further contributions and dropout is subsequently confirmed, we retain her as an immediate dropout ($t=0$).
We adopt this treatment as an analytical convention for recently active developers who make no contributions following exposure, rather than as evidence that the toxic interaction caused their dropout.
In contrast, if the last contribution occurs more than 30 days before the index date and dropout can already be confirmed, we exclude the pair because the developer had been inactive for an extended period before the toxic interaction.
If the last contribution occurs before the index date but dropout cannot be confirmed by the observation cutoff, we retain the pair as right-censored at the cutoff.

    \item \textit{Case 2: Last contribution occurs on or after the index date.}
If the developer subsequently drops out, we calculate the time-to-event as the number of days between the index date and their last observed contribution.
For example, Jon in Project A is directly exposed to toxicity on 2021/08/15 and makes his last contribution on 2021/10/20. Since his dropout can be confirmed before the observation cutoff, we assign an event indicator of 1 and a time-to-event of 66 days.
If dropout cannot be confirmed before the observation cutoff (2026/04/30), we treat the developer--project pair as right-censored, with the time-to-event corresponding to the number of days between the index date and the observation cutoff. 
For example, Bob in Table~\ref{tab:developer-level-sample-timeline} makes his last contribution on 2026/01/15, leaving only 105 days of observable inactivity before the observation cutoff.
Since his dropout cannot be confirmed, we assign an event indicator of 0 and a time-to-event of 867 days.
\end{itemize}

Applying the temporal-ordering rules in Case 1, we exclude 15 developer--project pairs whose dropout occurred before their first direct toxicity exposure.
This results in an exposed cohort of 1,221 developer--project pairs, of which 745 experience an observed dropout (including 77 immediate $t=0$ dropouts) and 476 are right-censored.

\phantomsection
\label{sec:des:tc2-2}
\pipelineStep{(TC-2-2) Construct timelines for comparable unexposed developers.}
Observing how long directly exposed developers remain active does not by itself establish whether their dropout patterns differ from those of otherwise comparable developers who have not been directly targeted by  toxic comments (i.e., those who are not mentioned in toxic comments).
We therefore construct a matched comparison group using risk-set matching~\cite{li2001balanced}, following established recommendations for matching observational data on pre-index characteristics~\cite{stuart2010matching}.
Below, we explain the details.

\textbf{Identify eligible unexposed developers:}
For each directly exposed developer, we identify potential counterparts in the same project who (i)~had begun contributing by the exposed developer's index date, (ii)~had not yet been directly exposed to toxicity, and (iii)~had contributed within the preceding 30 days.
We also apply the same 30-day recent-activity requirement to the exposed developer, ensuring that both developers were recently active at the index date.
Of the 1,221 exposed developer--project pairs, 1,178 satisfy this recent-activity requirement, and 1,176 of these have at least one eligible unexposed counterpart (154,074 candidate counterparts in total).

\begin{table}[t]
\centering
\caption{Illustrative example of candidate-control selection during risk-set matching.}
\label{tab:matching-example}
\footnotesize
\resizebox{\columnwidth}{!}{%
\begin{tabular}{llcccl}
\toprule
Exposed & Candidate  & Std. Freq.   & Recency   & Match  & Matching  \\
 Pair &  Control & Gap &  (days) &  Distance &  Outcome \\
\midrule
Anne--A & Bob--A   & 0.12 & 0.4 & 0.31 & Selected match \\
Anne--A & Marco--A & 0.18 & 0.7 & 0.55 & Eligible, not selected \\
Jon--B  & Sara--B  & 0.91 & 0.5 & --   & Fails frequency restriction \\
Jon--B  & PixC--B  & 0.30 & 1.7 & --   & Fails recency restriction \\
\bottomrule
\end{tabular}}
\end{table}

\begin{table*}[t]
\centering
\caption{Illustrative example of matched timelines for exposed developers and their unexposed counterparts.}
\label{tab:matched-timeline-example}
\footnotesize
\resizebox{0.9\textwidth}{!}{%
\setlength{\tabcolsep}{4pt}
\begin{tabular}{lllllccl}
\toprule
Pair &
Group &
Index Date ($t=0$) &
Last Contribution &
First Direct Exposure&
Event &
Time-to-Event (days)&
Status \\
 &
 &
 &
 &
 &
 &
 &
 \\
\midrule
Anne--A  & Exposed   & 2021/06/01 & 2021/05/30 & 2021/06/01 & 1 & 0   & Immediate dropout \\
Bob--A   & Unexposed & 2021/06/01 & 2022/02/14 & 2021/09/15 & 0 & 106 & Right-censored at own exposure \\
\midrule
Kemal--C & Exposed   & 2023/11/10 & 2024/06/05 & 2023/11/10 & 1 & 208 & Dropout \\
Lina--C  & Unexposed & 2023/11/10 & 2023/11/02 & --         & 1 & 0   & Immediate dropout \\
\midrule
Mia--D   & Exposed   & 2024/03/01 & 2026/04/12 & 2024/03/01 & 0 & 790 & Right-censored at cutoff \\
Omar--D  & Unexposed & 2024/03/01 & 2024/09/20 & --         & 1 & 203 & Dropout \\
\bottomrule
\multicolumn{8}{l}{Event = 1 indicates dropout; 0 = right-censored at 2026/04/30 or, for unexposed developers, at their own first direct exposure.}
\end{tabular}}
\end{table*}

\textbf{Select one unexposed counterpart for each exposed developer:}
Since an exposed developer may have multiple eligible unexposed counterparts, we select the one with the most similar contribution history.
To do so, we compute four characteristics using only activity observed before the index date: developer tenure, measured as the number of days since the developer's first contribution; total number of contributions; contribution frequency, calculated as the number of contributions divided by tenure; and recency, measured as the number of days since the most recent contribution.
We apply a $\log(1+x)$ transformation to these characteristics and calculate the standardized Euclidean distance between each exposed developer and their eligible counterparts.
We additionally require the standardized difference in log-transformed contribution frequency to be no greater than 0.75 and the difference in pre-index recency to be no greater than one day.
For eligible counterparts satisfying both restrictions for a given exposed developer, 
we calculate the  Euclidean distance between each exposed developer and their eligible counterparts, i.e., the square root of the sum of squared differences in the four log-transformed characteristics, each divided by its standard deviation across all exposed developers and candidate counterparts.
Then, we select the unexposed developer with the smallest Euclidean distance.
Table~\ref{tab:matching-example} provides a synthetic example of this selection process.
For example, consider Anne in Table~\ref{tab:matching-example}.
Both Bob and Marco are eligible counterparts who satisfy the matching restrictions; Bob has the smaller matching distance and is therefore selected.
Neither candidate for Jon satisfies both restrictions, so Jon remains in the exposed cohort but is excluded from the matched comparison.
This process yields 1,020 matched exposed--unexposed developer pairs.

Of the 1,178 exposed developer--project pairs satisfying the recent-activity requirement, 158 could not be matched: two had no eligible unexposed counterparts, while 156 had candidates that did not satisfy the matching restrictions.
These 158 pairs are excluded from the matched comparison but retained in the exposed-only analysis.
Since matching is performed separately at each exposed developer's index date, the same unexposed developer may be selected as a counterpart for multiple exposed developers.
Thus, the 1,020 matched pairs comprise 1,020 exposed and 892 distinct unexposed developers.
Next, for each matched pair, we construct a timeline for the unexposed developer to enable a direct comparison between the two groups.
Table~\ref{tab:matched-timeline-example} provides illustrative examples of these timelines described below.

\textbf{Determine index date ($t=0$).}
Because an unexposed developer has not been exposed to toxicity, they have no exposure date of their own.
Instead, they inherit the index date of the exposed developer they are matched to.
For example, if Anne is directly exposed to toxicity on 2021/06/01 and Bob is selected as her counterpart (Table~\ref{tab:matched-timeline-example}), Bob's timeline for this match also starts on 2021/06/01.
This allows us to compare what happens to Anne after her exposure with what happens to Bob over the same period.

\textbf{Determine event (dropout).} 
For both developers in a matched pair, the event of interest is developer dropout.
We therefore apply the same dropout definition as in TC-2-1: if Bob (Table~\ref{tab:matched-timeline-example}) stops contributing and 180 days of subsequent inactivity can be confirmed before the observation cutoff, his observation is an observed dropout (event = 1); otherwise, it is right-censored (event = 0). 
Note that an unexposed developer may themselves become directly exposed to toxicity after the index date.
If this happens before they drop out, they no longer represent an unexposed developer from that point on, so we end their observation at their own first exposure and treat it as right-censored (event = 0).
For example, Bob  (Table~\ref{tab:matched-timeline-example}) is directly targeted by a toxic comment on 2021/09/15 while still active; his unexposed timeline ends after 106 days as right-censored, though he continues contributing afterwards.

\textbf{Compute time-to-event.}
The time-to-event is the number of days from the index date to the dropout or censoring time, computed as in TC-2-1.
For example, in Table~\ref{tab:matched-timeline-example}, Omar drops out 203 days after his index date, whereas Lina's last contribution falls within the 30 days before her index date and her dropout is later confirmed, so she is an immediate dropout ($t=0$), exactly as an exposed developer would be.
An unexposed developer who remains active until the observation cutoff is right-censored at the cutoff.
Among the resulting 1,020 matched pairs, 626 exposed developers experience an observed dropout (including 68 immediate dropouts) and 394 are right-censored.
Among the unexposed counterparts in the pairs, 566 experience an observed dropout (including 84 immediate dropouts) and 454 are right-censored; of these censored observations, 176 end early because the unexposed developer later became directly exposed to toxicity.
We use these timelines to answer RQ2 in Section~\ref{sec:res:rq2} as well as RQ3 in Section~\ref{sec:res:rq3}.

%% file: results/results.tex
\section{\RqOne}\label{sec:res:rq1}

\textbf{Approach}---Our goal in this RQ is to estimate the incubation period of toxicity in gaming and non-gaming projects, defined as the time from project creation to the first observed toxic interaction.
To do so, we use the project-level timelines constructed in \hyperref[sec:des:tc:tc1]{(TC-1)}, where an event corresponds to the first toxic comment directed at one or more project contributors (i.e., a comment with a toxicity probability score $\geq 0.35$ and a contributor-target score $\geq 0.50$).
Projects with no observed toxic interactions during the observation window are treated as right-censored.

To examine when toxicity first emerges in projects, we consider the survival function $S(t)$, which represents the probability that a project remains toxicity-free beyond time $t$.
Let $T$ denote the time from project creation to the first toxic interaction (i.e., the time-to-event column in Table~\ref{tab:project-level-sample-timeline}).
The survival function is defined as $S(t) = P(T>t)$


We estimate this survival function using the Kaplan--Meier estimator~\cite{kaplan1958nonparametric}, a nonparametric method that accounts for right-censored observations:

\begin{equation}
\label{eqn:estimator}
    \hat{S}(t) =
    \prod_{t_i \le t}
    \left(
        1 - \frac{d_i}{n_i}
    \right),
\end{equation}

\noindent where $t_i$ denotes the observed event times in chronological order, $d_i$ is the number of projects experiencing their first toxic interaction at time $t_i$, and $n_i$ is the number of projects still under observation and not yet exposed to toxicity immediately before time $t_i$.
We use the \texttt{survival}\footnote{\label{fn:R-package}\href{https://cran.r-project.org/web/packages/survival/index.html}{https://cran.r-project.org/web/packages/survival/index.html}} package in \texttt{R} to generate Kaplan--Meier curves for the three PR-frequency groups (PRF-L, PRF-M, and PRF-H), separately for gaming and non-gaming projects.

\begin{table}[t]
\centering
\caption{Toxicity incubation by project domain and PR frequency.
The 1--5-year columns report cumulative incidence ($1-\hat{S}(t)$);
$p$-values are from Holm-adjusted log-rank tests comparing domains within each PRF group.}
\label{tab:rq1-domain}
\footnotesize
\setlength{\tabcolsep}{3pt}
\resizebox{\columnwidth}{!}{\begin{tabular}{llrrrrrc}
\toprule
\textbf{PRF} &
\textbf{Domain} &
\textbf{1 yr} &
\textbf{2 yr} &
\textbf{3 yr} &
\textbf{5 yr} &
\textbf{Entire} &
\textbf{Log-Rank} \\
 &
 &
 &
 &
 &
 &
\textbf{Period} &
\textbf{Adj. $p$} \\

\midrule
\multirow{2}{*}{Low}
 & Gaming     & 17.0\% & 18.0\% & 21.0\% & 25.2\% & 32.0\% &
 \multirow{2}{*}{0.170} \\
 & Non-gaming &  9.0\% &  9.0\% & 13.0\% & 19.2\% & 24.0\% & \\
\midrule
\multirow{2}{*}{Medium}
 & Gaming     & 19.0\% & 32.0\% & 38.4\% & 48.2\% & 51.0\% &
 \multirow{2}{*}{0.020*} \\
 & Non-gaming & 10.0\% & 17.0\% & 23.3\% & 34.6\% & 34.0\% & \\
\midrule
\multirow{2}{*}{High}
 & Gaming     & 40.0\% & 52.0\% & 60.6\% & 73.7\% & 72.0\% &
 \multirow{2}{*}{$<0.001$*}\\
 & Non-gaming & 15.0\% & 16.0\% & 26.2\% & 33.2\% & 31.0\% & \\
\midrule
\multirow{2}{*}{Overall}
 & Gaming     & 25.3\% & 34.0\% & 39.7\% & 47.1\% & 51.7\% & \\
 & Non-gaming & 11.3\% & 14.0\% & 20.5\% & 28.5\% & 29.7\% & \\
\bottomrule
\multicolumn{8}{l}{\footnotesize
* Statistically significant after Holm correction ($p<0.05$).}
\end{tabular}}
\end{table}

\begin{figure}[t]
    \centering
    \subfloat[Gaming projects\label{fig:km-prf-gaming}]{
        \includegraphics[width=0.8\linewidth]
        {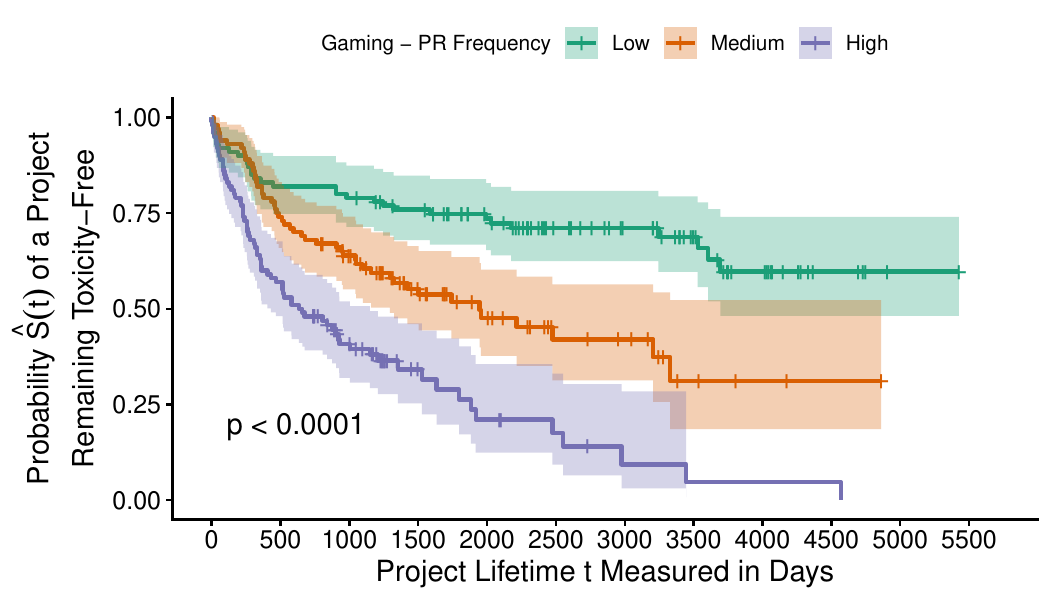}
    }
    \hfill
    \subfloat[Non-gaming projects\label{fig:km-prf-non-gaming}]{
        \includegraphics[width=0.8\linewidth]
        {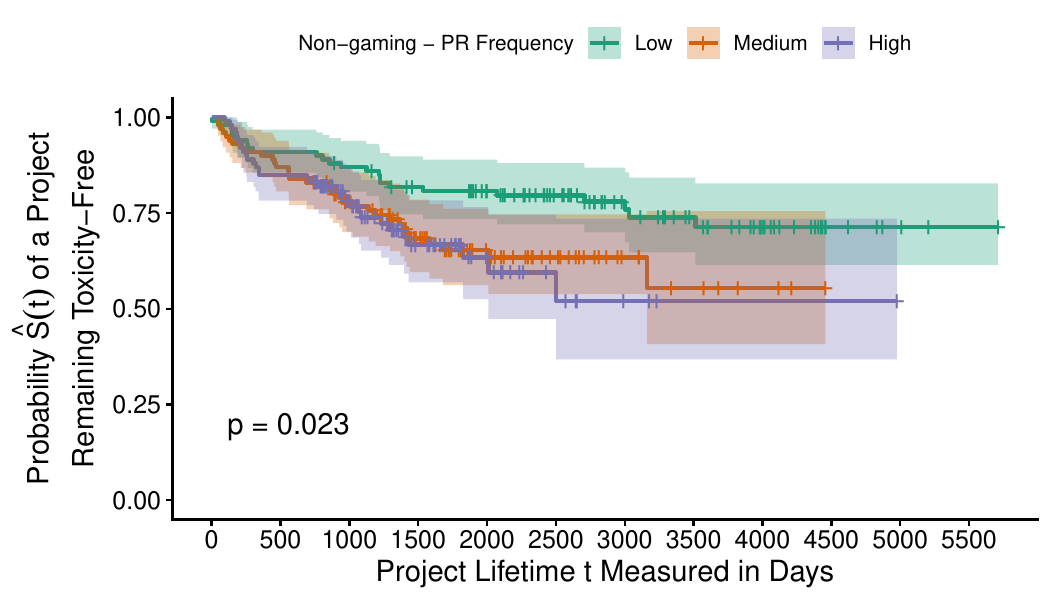}
    }
    \caption{Kaplan--Meier curves for project-level toxicity incubation across PR-frequency groups.}
    \label{fig:km-prf-domain}
\end{figure}

\begin{figure}[t]
    \centering
    \subfloat[Gaming projects\label{fig:rq2-matched-survival-gaming}]{
        \includegraphics[width=0.8\linewidth]
        {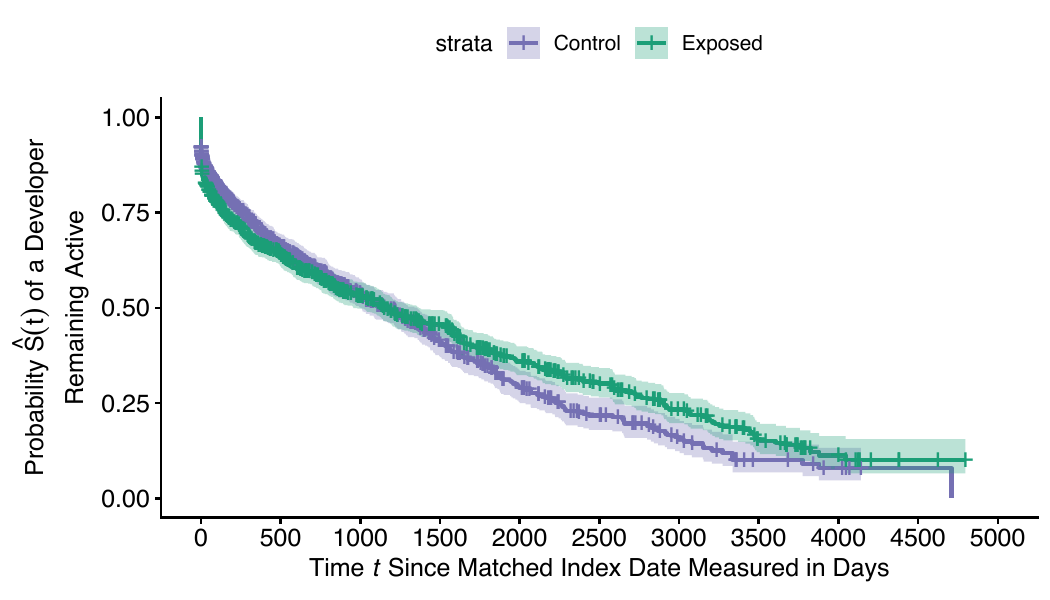}
    }
    \hfill
    \subfloat[Non-gaming projects\label{fig:rq2-matched-survival-nongaming}]{
        \includegraphics[width=0.8\linewidth]
        {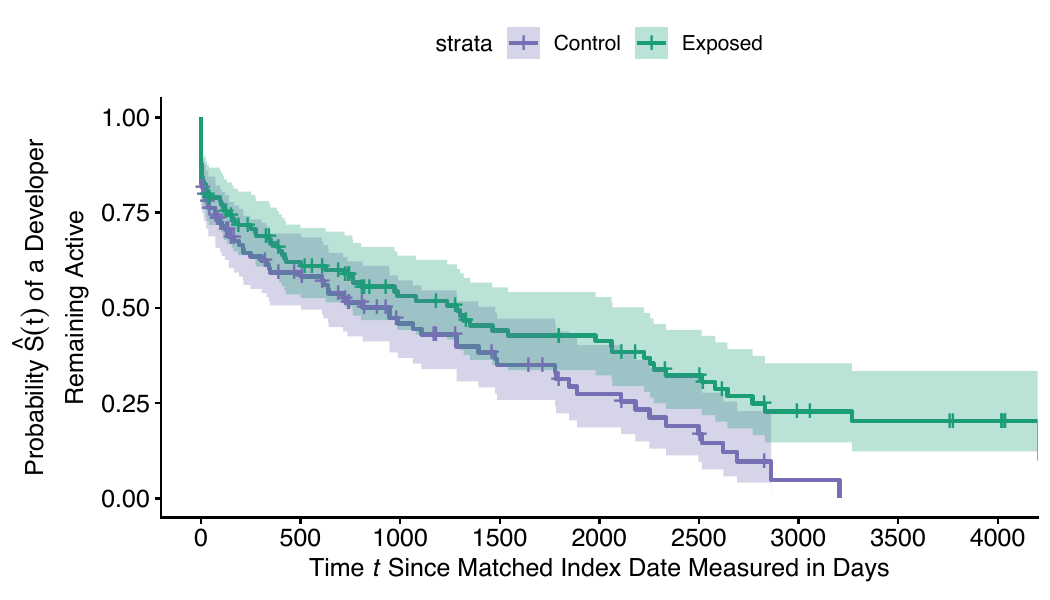}
    }
    \caption{Kaplan--Meier  curves comparing directly exposed developers with their matched unexposed counterparts.}
    \label{fig:rq2-matched-survival}
\end{figure}

\noindent\textbf{Results}---Table~\ref{tab:rq1-domain} summarizes the estimated cumulative incidence of toxicity, expressed as percentages, i.e., $(1-\hat{S}(t))\times100$, at different project ages, accounting for right-censoring; the ``Entire Period'' column instead reports the observed percentage of projects with at least one contributor-directed toxic comment during the observation period.
The table also reports the Holm-adjusted log-rank test results comparing the time-to-toxicity distributions of Gaming and Non-gaming projects within each PR-frequency group.
Below are our observations.

\textbf{Observation 1: Gaming projects exhibit a higher incidence of toxicity than Non-gaming projects, with significant incubation differences in Medium- and High-PR-frequency groups.}
Table~\ref{tab:rq1-domain} shows that, overall, 155~(51.7\%) of the 300 Gaming projects exhibit at least one contributor-directed toxic interaction during the observation period, compared with 89 (29.7\%) of the 300 Non-gaming projects. The Kaplan–Meier estimates further show that Gaming projects have a higher estimated cumulative incidence of toxicity than Non-gaming projects consistently over the years after project creation across all PR-frequency groups. By the fifth year, the estimated cumulative incidence ranges from 25.2\% to 73.7\% in Gaming projects, compared with 19.2\% to 34.6\% in Non-gaming projects.
However, the statistical significance of these differences varies by PR frequency. Pairwise log-rank tests in the table reveal statistically significant differences between Gaming and Non-gaming projects at Medium ($p=0.020$) and High ($p=9.43\times10^{-9}$) PR-frequency levels, but not at Low PR frequency ($p=0.170$), after Holm correction.

\textbf{Observation 2: In Gaming projects, toxicity incubates earlier in High-PR-frequency projects than in Medium- and Low-PR-frequency ones, a pattern less pronounced in Non-gaming projects.}
Figure~\ref{fig:km-prf-domain} visualizes the Kaplan--Meier survival curves, where the x-axis represents the time elapsed since project creation (in days) and the y-axis represents the estimated survival  probability, i.e., $\hat{S}(t)$.
Figure~\ref{fig:km-prf-domain}a shows that the survival probability of High-PR-frequency Gaming projects declines more rapidly during the early years of project development than that of Medium- and Low-PR-frequency Gaming projects.
For example, an estimated 40\% of High-PR-frequency Gaming projects experience their first toxic interaction within the first year, compared with 19\% and 17\% of Medium- and Low-PR-frequency Gaming projects, respectively (Table~\ref{tab:rq1-domain}).
To examine whether toxicity incubation differs across project activity levels, we use pairwise log-rank tests to compare the survival functions of the three PR-frequency groups, separately within gaming and non-gaming projects; see Table~\ref{tab:pairwise_logrank}.
Accordingly, we observe  statistically significant differences among all three PR-frequency groups.

In contrast, the Kaplan--Meier curves for Non-gaming projects in Figure~\ref{fig:km-prf-domain}b are closer together, with largely overlapping confidence intervals.
Within the first year, 15\%, 10\%, and 9\% of High-, Medium-, and Low-PR-frequency Non-gaming projects encounter toxicity, respectively.
Although Low-PR-frequency projects differ significantly from both Medium- and High-PR-frequency projects, the difference between Medium- and High-PR-frequency projects is not statistically significant ($p=0.723$ in Table~\ref{tab:pairwise_logrank}).

\begin{table}[t]
\centering
\caption{Holm-adjusted pairwise log-rank test results comparing PR-frequency groups within each domain.}
\label{tab:pairwise_logrank}
\footnotesize
\setlength{\tabcolsep}{4pt}
\begin{tabular}{lcc}
\toprule
\textbf{Comparison} &
\textbf{Gaming} &
\textbf{Non-gaming} \\
\midrule
Low vs Medium
    & $5.04\times10^{-4}$*
    & 0.048* \\
Low vs High
    & $2.37\times10^{-12}$*
    & 0.029* \\
Medium vs High
    & $8.67\times10^{-5}$*
    & 0.723 \\
\bottomrule
\multicolumn{3}{l}{\footnotesize * Adjusted $p$-value is significant ($p<0.05$).}
\end{tabular}
\end{table}

\begin{tcolorbox}
In comparison to Non-gaming projects, a greater proportion of Gaming projects exhibit toxic interactions, with significantly shorter toxicity incubation periods at Medium and High PR-frequency levels.
\end{tcolorbox}

\section{\RqTwo}\label{sec:res:rq2}

\textbf{Approach}---This RQ examines developer retention following direct exposure to toxicity across Gaming and Non-gaming projects.
Using the developer-level timelines constructed in \hyperref[sec:des:tc:tc2], which record event indicators (dropout or right-censoring) and time-to-event, we estimate Kaplan--Meier survival curves for directly exposed developers and their matched unexposed counterparts.
We estimate Kaplan--Meier survival curves to compare these two groups separately within Gaming and Non-gaming projects.
The survival probability represents the probability that a developer remains active in the project beyond time $t$ since the index date (i.e., the date of the exposed developer's first direct exposure to toxicity). 
Figures~\ref{fig:rq2-matched-survival-gaming} and~\ref{fig:rq2-matched-survival-nongaming} show the Kaplan--Meier survival curves of directly exposed developers and their matched unexposed counterparts separately for Gaming and Non-gaming projects.

\noindent\textbf{Results}---Although direct exposure to toxicity might be expected to be associated with higher developer dropout, these figures show a more nuanced pattern. 

\textbf{Observation 3: In Gaming projects, directly exposed developers exhibit slightly higher dropout in the short term, but the difference narrows and eventually reverses over time.}
In Gaming projects (906 matched pairs\footnote{Each matched pair consists of a directly exposed developer and a comparable unexposed developer from the same project. See \hyperref[sec:des:tc2-2]{TC-2-2}.} in Figure~\ref{fig:rq2-matched-survival-gaming}), the survival curve of exposed developers lies below that of their matched unexposed counterparts shortly after the index date.
Within 30 days, the estimated cumulative dropout is 17.5\% among exposed developers and 13.2\% among unexposed developers.
This difference narrows over time, with estimated cumulative dropout reaching 33.6\% versus 29.3\% after one year and 41.6\% versus 40.2\% after two years.
The survival curves cross after approximately three years, beyond which exposed developers exhibit a slightly higher estimated probability of remaining active.

\textbf{Observation 4: In Non-gaming projects, directly exposed developers exhibit higher estimated retention than their matched unexposed counterparts, although the evidence is less conclusive.}
In Non-gaming projects (114 matched pairs in Figure~\ref{fig:rq2-matched-survival-nongaming}), the survival curve of exposed developers generally lies above that of their matched unexposed counterparts.
Unlike Gaming projects, the separation between the curves tends to consistently increase over time, showing higher estimated retention among exposed developers.
However, the confidence intervals overlap substantially, and the relatively small number of matched pairs limits the precision of these estimates.

\begin{tcolorbox}
In Gaming projects, directly exposed developers exhibit slightly higher dropout than their matched unexposed counterparts within the first two--three years, but this difference diminishes over time. In Non-gaming projects, exposed developers show higher estimated retention, although the evidence remains inconclusive due to the smaller sample size.
\end{tcolorbox}

\section{\RqThree} \label{sec:res:rq3}
\textbf{Approach}---To investigate whether the association between direct exposure to toxicity and dropout varies across project and developer characteristics, we analyze the 1,020 matched exposed--unexposed pairs constructed in \hyperref[sec:des:tc2-2]{TC-2-2}. 
For each matched pair, we consider three characteristics:

\begin{itemize}
  \setlength{\leftskip}{-1em}     
  \setlength{\itemindent}{0em}    
  \setlength\itemsep{0em}      
  \setlength\parskip{0pt}      
  \setlength\parsep{0pt} 
    \item \textit{Project domain}. We distinguish between Gaming and Non-gaming projects to examine whether the association between toxicity exposure and developer dropout differs across the two domains.
    
    \item \textit{Tenure}. Newcomers may be more vulnerable to toxicity due to their limited social ties within the project community~\cite{steinmacher2015systematic}; we distinguish between newcomers (fewer than 90 days of project tenure) and established developers (at least 90 days), based on the exposed developer's tenure at the index date.
    
    \item \textit{Thread ownership}. Developers may respond differently to toxicity in discussions they initiate themselves due to greater personal investment in their contributions. We therefore distinguish between first direct exposures occurring in threads opened by the exposed developer (302; 29.6\%) and those opened by other developers.

\end{itemize}

We then fit a Cox proportional-hazards model~\cite{cox1972regression} to examine the association between direct toxicity exposure and developer dropout over time while accounting for right-censored observations. We include interaction terms~\cite{chambless2007test,vanderweele2014tutorial} between 
exposure and each characteristic to determine whether this association differs by project domain, developer tenure, or thread ownership; we use Non-gaming projects, established developers, and threads opened by other developers as the respective reference categories. 
We stratify the model by matched pair to account for differences in baseline dropout risk between pairs and use robust standard errors clustered by developer--project pair.
We assess the proportional-hazards assumption using the Grambsch--Therneau test~\cite{grambsch1994proportional}. The assumption holds for every term ($p \geq 0.08$) and globally ($\chi^2 = 7.22$, $df = 4$, $p = 0.125$).

\noindent\textbf{Results}---Table~\ref{tab:rq3-hr} presents the estimated hazard ratios (HRs) for all eight combinations of these characteristics and interaction effects that indicate whether the association between exposure and dropout differs by each characteristic.

\begin{table}[t]
\centering
\caption{Association between direct exposure to toxicity and developer 
dropout by project domain, newcomer status, and thread ownership.}
\label{tab:rq3-hr}
\footnotesize
\setlength{\tabcolsep}{3pt}
\resizebox{\columnwidth}{!}{\begin{tabular}{lllrcc}
\toprule
\textbf{Domain} &
\textbf{Tenure} &
\textbf{Thread} &
\textbf{Pairs} &
\textbf{HR [95\% CI]} &
\textbf{$p$} \\
\midrule
\multicolumn{6}{l}{\textit{Subgroup hazard ratios}} \\
\midrule
Gaming & Newcomer & Other & 147 & 1.30 [1.06, 1.58] & 0.011* \\
Gaming & Newcomer & Own   & 95  & 1.66 [1.31, 2.09] & $<0.001$* \\
Gaming & Established & Other & 498 & 0.87 [0.75, 1.00] & 0.056 \\
Gaming & Established & Own   & 166 & 1.11 [0.90, 1.38] & 0.325 \\
\midrule
Non-gaming & Newcomer & Other & 22 & 0.72 [0.52, 0.99] & 0.042* \\
Non-gaming & Newcomer & Own   & 15 & 0.92 [0.66, 1.28] & 0.618 \\
Non-gaming & Established & Other & 51 & 0.48 [0.35, 0.67] & $<0.001$* \\
Non-gaming & Established & Own   & 26 & 0.62 [0.43, 0.88] & 0.007* \\
\midrule
\multicolumn{4}{l}{\textit{Interaction effects}} &
\textbf{HR ratio [95\% CI]} & \textbf{$p$} \\
\midrule
\multicolumn{4}{l}{Exposure $\times$ newcomer}
    & 1.49 [1.20, 1.85] & $<0.001$* \\
\multicolumn{4}{l}{Exposure $\times$ Gaming}
    & 1.80 [1.31, 2.47] & $<0.001$* \\
\multicolumn{4}{l}{Exposure $\times$ own thread}
    & 1.28 [1.02, 1.60] & 0.033* \\
\bottomrule

\multicolumn{6}{l}{\footnotesize * Statistically significant ($p<0.05$).}
\end{tabular}}
\end{table}

\textbf{Observation 5: Direct exposure to toxicity is associated with a higher dropout hazard among newcomers in Gaming projects, but not among established developers.}
Table~\ref{tab:rq3-hr} shows that an HR ratio of 1.49 for the interaction between exposure and newcomers indicates that the HR comparing exposed developers with their matched unexposed counterparts is 49\% higher for newcomers than for established developers when project domain and thread ownership are held constant; this interaction is statistically significant ($p<0.001$).
The estimated HRs suggest that this difference is particularly 
pronounced in Gaming projects. Specifically, directly exposed newcomers in Gaming projects exhibit a significantly higher dropout hazard than their matched unexposed counterparts, regardless of thread ownership, with an estimated 30\% higher dropout hazard for those exposed in threads opened by others (HR = 1.30) and a 66\% higher dropout hazard for those exposed in their own threads (HR = 1.66) than that of their matched unexposed counterparts.
In contrast, we find no statistically significant difference among established developers for either thread category ($p=0.056$ and $p=0.325$, respectively).
In contrast, in Non-gaming projects, the estimated hazard ratios are below one for both newcomers and established developers, regardless of thread ownership. Consistent with this difference, the interaction between exposure and project domain is statistically significant (HR ratio = 1.80, $p<0.001$), indicating that the exposure--dropout hazard ratio is approximately 80\% higher in Gaming projects than in Non-gaming projects.
Overall, these findings suggest that newcomers in Gaming projects may be particularly vulnerable to disengagement following direct exposure to toxicity.

\textbf{Observation 6: The exposure--dropout hazard ratio is higher when developers first encounter toxicity in their own threads.}
The interaction between exposure and thread ownership is statistically significant (HR ratio = 1.28, $p=0.033$), indicating that the exposure--dropout hazard ratio is 28\% higher when the first toxic comment occurs in an issue report or PR opened by the exposed developer than when it occurs in a thread opened by another developer, holding newcomer status and project domain constant.
This difference is also reflected in the estimated HRs 
in Table~\ref{tab:rq3-hr}, which are consistently higher 
for exposures occurring in developers' own threads.
Among newcomers in Gaming projects, those exposed to toxicity in their own threads exhibit a 66\% higher estimated dropout hazard than their matched unexposed counterparts (HR = 1.66), whereas those exposed in threads opened by others exhibit a 30\% higher estimated dropout hazard (HR = 1.30).
Thus, beyond tenure and project domain, the context of a developer's first toxicity encounter is relevant to understanding subsequent dropout.

\begin{tcolorbox}
Besides the project domain, the association between direct exposure to toxicity and developer dropout varies by developers' tenure as well as thread ownership. In Gaming projects, directly exposed newcomers exhibit a significantly higher dropout hazard than their matched unexposed counterparts, whereas no significant difference is observed among established developers. The highest estimated hazard ratio in Gaming projects occurs among newcomers first exposed in their own threads.
\end{tcolorbox}

%% file: tool/tool.tex
\section{\tool{}}
\label{sec:tool}

Our findings show that contributor-directed toxicity is more prevalent in Gaming projects (RQ1), where directly exposed developers exhibit higher cumulative dropout than their matched unexposed counterparts within two to three years of exposure (RQ2), particularly among newcomers first exposed in their own threads (RQ3).
Thus, to raise awareness of potentially toxic language, we develop \tool{},\textsuperscript{\ref{fn:toxiguard}} a Google Chrome extension that flags such language and suggests rephrasings before comments are posted.

\begin{figure}[t]
  \centering
  \includegraphics[width=\linewidth]{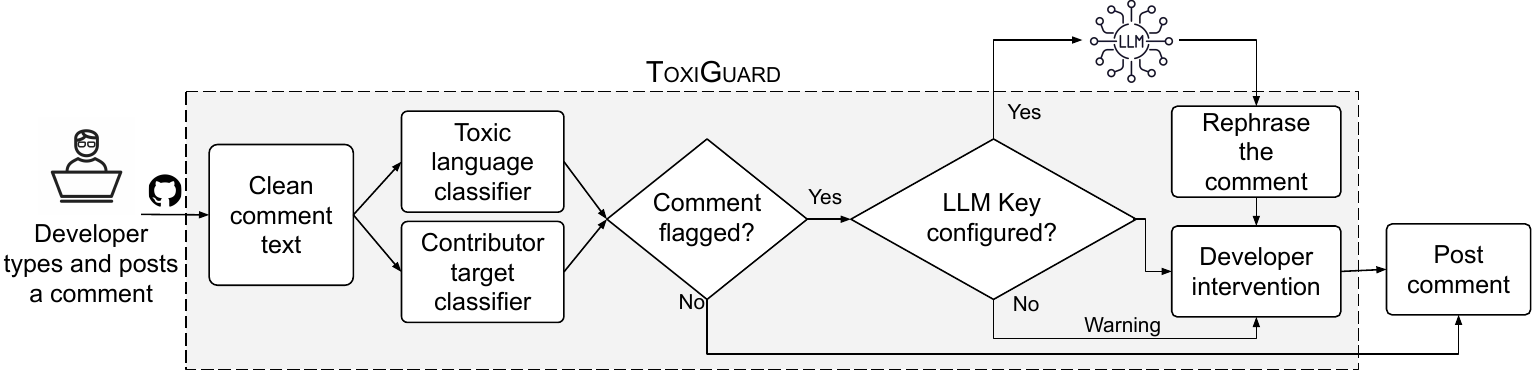}
  \caption{Overview of the \tool{} workflow.}
  \label{fig:tool-overview}
\end{figure}

\noindent\textbf{Approach}---Figure~\ref{fig:tool-overview} provides an overview of \tool{}. Below, we describe the steps in detail.

\textbf{Clean the comment.} When a developer attempts to post a comment to a GitHub issue report or PR, \tool{} first preprocesses the draft using the process described in Section~\hyperref[sec:des:dp:dp1]{3.3 DP-1}, removing quoted text, code, and URLs while replacing mentions and email addresses with placeholders.

\textbf{Flag the comment.} To determine whether the comment contains toxic language, \tool{} applies the two classifiers developed in Section~\ref{sec:des:td}.
By default, \tool{} flags a comment when the toxic-language classifier's score is at least 0.35; the contributor-target classifier (threshold = 0.50) then indicates whether the comment appears to be directed at another contributor.
Users can adjust both thresholds and can choose to be warned only about contributor-directed toxicity, in which case toxic comments below the contributor-target threshold are posted without intervention.
Both classifiers are executed locally within the browser using the 
quantized models described in Section~\hyperref[sec:des:td:al]{3.4~TD-2}, 
eliminating the need for dedicated GPU resources.
If a comment is not flagged, it is posted without intervention.
Otherwise, \tool{} attempts to rephrase the comment.

\textbf{Rephrase the comment.}
\tool{} checks whether the commenter has configured an LLM API key (an OpenAI API key in our default implementation).
If so, \tool{} prompts an LLM (GPT-5 Nano) to remove or neutralize toxic expressions while preserving the original technical content, requests, and questions.
The default prompt is available in our replication package~(\texttt{Prompt-Tool-Rewrite}), and can be modified 
by the developer through \tool{}'s settings.
To avoid unhelpful rephrasings, \tool{} applies two heuristic guardrails to the LLM's output: it discards a suggested rephrasing if it is (i) identical to the original comment, as it does not mitigate the toxic language, or (ii) substantially longer than the original comment (more than 1.5 times its length plus 40 characters), as excessive length may indicate the introduction of unnecessary content.

\tool{} then alerts the commenter about the potentially toxic language and presents the suggested rephrasing if it passes both guardrails.
The commenter can accept the suggested rephrasing, modify and accept it, continue editing the original comment, or post it unchanged.
If no API key is configured or the suggested rephrasing is discarded, \tool{} presents only a warning, allowing the commenter to revise the original comment.
The implementation of \tool{}, along with setup instructions for Google Chrome, is available online.\textsuperscript{\ref{fn:toxiguard}}


\noindent\textbf{Evaluation}---To evaluate \tool{}, we randomly sample 400 comments from the 
2,715 comments manually labelled as toxic in 
Section~\hyperref[sec:des:td]{3.4 TD-1-1}.
As our evaluation aims to assess the ability of \tool{} to 
address toxic language regardless of its target, we consider 
a configuration that warns developers about both 
contributor-directed and other forms of toxicity.
We simulate the use of \tool{} by applying its 
preprocessing, flagging, and rephrasing steps to the 
sampled comments. 
To evaluate rephrasing, we apply the rephrasing step to all 400 sampled 
comments. We assess \tool{} along two dimensions:

\begin{enumerate}
  \setlength{\leftskip}{-1em}     
  \setlength{\itemindent}{0em}    
  \setlength\itemsep{0em}      
  \setlength\parskip{0pt}      
  \setlength\parsep{0pt} 
    \item \textit{Overhead latency}. We measure the processing time 
    (i.e., the latency introduced by \tool{}) for each of the 400 
    comments and report the median and 95th-percentile processing 
    times for cleaning and classification (for flagging purposes) 
    and LLM-based rephrasing. See Table~\ref{tab:tool-overhead}.
    We measure the initial model download time separately as 
    a one-time setup cost.
    
    \item \textit{Quality}. The second author of this paper independently assesses the quality of each suggested rephrasing based on two quality criteria:
    (1) \textit{toxicity removal}, i.e.,  whether the rephrasing removes or neutralizes toxic expressions; and
    (2) \textit{content preservation}, i.e., whether the rephrasing preserves the original technical content, requests, questions, and underlying concerns expressed through toxic language without introducing new information.
    Each criterion is assessed using a binary judgment (\textit{yes} or \textit{no}), with success requiring both criteria to be satisfied.
    See Table~\ref{tab:tool-suggestions}.
\end{enumerate}


\begin{table}[t]
\centering
\caption{Processing overhead of \tool{} 
(Apple M4, 32\,GB RAM, Chrome~157, CPU only; GPT-5 Nano).}
\label{tab:tool-overhead}
\footnotesize
\setlength{\tabcolsep}{5pt}
\resizebox{0.6\columnwidth}{!}{
\begin{tabular}{lrr}
\toprule
\textbf{Processing step} & \textbf{Median} & \textbf{P95} \\
\midrule
Cleaning and flagging (s) & 0.28  & 1.68 \\
LLM rephrasing (s)             & 4.20 & 7.09 \\
Total processing time (s)        & 4.57 & 7.81 \\
\bottomrule
\end{tabular}}
\end{table}


\textbf{Observation 7: \tool{} introduces a median latency of less than five seconds, with most of the processing time attributed to rephrasing.}
Before processing a comment, \tool{} incurs a one-time setup cost when it is first used; downloading and loading the two quantized models take 17--39~s in our runs, depending on network speed, whereas subsequent sessions load the models from the browser's local cache in approximately 1.1~s.
Table~\ref{tab:tool-overhead} shows that cleaning and flagging (i.e., classification) take a median of 0.28~s, while rephrasing takes a median of 4.20~s.
Across 400 sampled toxic comments, the median total processing time is 4.57~s.

\begin{table}[t]
\centering
\caption{Quality of the 393 rephrasings suggested by \tool{}.}
\label{tab:tool-suggestions}
\footnotesize
\setlength{\tabcolsep}{4pt}
\resizebox{0.6\columnwidth}{!}{
\begin{tabular}{lc}
\toprule
\textbf{Criterion} & \textbf{Percentage} \\
\midrule
Toxicity successfully removed & 69.5\% \\
Original content preserved & 94.7\% \\
Both criteria satisfied & 65.1\% \\
\bottomrule
\end{tabular}}
\end{table}

\textbf{Observation 8: The rephrasing component of \tool{} 
satisfies both quality criteria in 65.1\% of its suggestions.}
\tool{} generates a suggested rephrasing for 393 of the 400 comments (98.3\%).
For the remaining seven, the guardrails that we implement discard the LLM's suggestion, so no suggestion is shown.
Table~\ref{tab:tool-suggestions} shows that 69.5\% of the suggestions remove or neutralize toxic language, 94.7\% preserve the original content without adding new information, and 65.1\% satisfy both criteria.

\noindent\textbf{Error Analysis}---A closer analysis of the 120 suggested rephrasings that do not successfully remove the toxic language shows that, in most cases, the rephrasing softens explicit toxic expressions, such as profanity and insults, but retains subtler forms of toxicity, such as sarcasm, condescension, or accusatory phrasing (e.g., \textit{``In the time it took you to make this issue, this could have been fixed already''}).  
Nevertheless, 116 of these 120 rephrasings preserve the commenter's message over removing subtle forms of toxicity. Given that the primary goal of \tool{} is to raise awareness of potentially toxic language and assist developers in rephrasing their comments, developers remain free to further revise the suggested rephrasing as they see fit. Developers may also select a different LLM (other than GPT-5 Nano) as per their preferences through \tool{}'s settings.

%% file: discussion.tex
\section{Implications}
\label{sec:discussion}

\textbf{Project maintainers may proactively mitigate incubation of toxicity and prioritize support for newcomers.}
Our findings show that toxicity emerges earlier and more frequently in Gaming projects, particularly those with high PR frequency (Observations 1 and 2); and newcomers in Gaming projects are particularly vulnerable to dropout following direct exposure, especially in their own threads (Observations 5 and 6).
We recommend that maintainers establish communication guidelines early, actively moderate discussions, and support newcomers exposed to toxicity.
As a preventive measure, we encourage OSS contributors to use \tool, which suggests constructive rephrasings before comments are posted, effectively neutralizing toxicity while preserving technical content, with a median processing delay of less than five seconds (Observations 7 and 8).

\noindent\textbf{OSS communities may not rely solely on developer retention as an indicator of community health.}
Despite the higher prevalence of toxicity in Gaming projects, direct exposure does not consistently correspond to higher developer dropout (Observation 3).
Developers may continue contributing despite experiencing toxicity, potentially due to their commitment to the project or the normalization of harmful communication.
Therefore, we recommend that OSS communities monitor not only developer retention but also the prevalence and nature of toxic interactions, as continued participation does not necessarily indicate a healthy community.

\noindent\textbf{Researchers should investigate toxicity exposure beyond the characteristics of the targeted developer.}
An interesting finding of our study is that the association between direct exposure to toxicity and developer dropout varies not only by developer tenure and project domain but also by whether developers receive toxic comments in discussions they initiate themselves (Observation 6).
This raises questions about whether developers perceive toxicity differently when it occurs in response to their own contributions rather than during their participation in discussions initiated by others.
Future research should investigate how the context of toxic interactions, including developers' personal investment in the underlying contribution, shapes their responses to toxicity.
Such insights could inform the design of tailored strategies for toxicity mitigation.

%% file: ttv.tex
\section{Threats to Validity}

\noindent\textbf{Construct Validity}---Our study relies on two RoBERTa-based classifiers to identify toxic language and determine whether it targets project contributors. Although we train and evaluate these classifiers using manually annotated comments, classification errors remain possible. In particular, the refined toxic-language classifier achieves a recall of 0.582 on the held-out test set, suggesting that some toxic interactions may remain undetected. Furthermore, our LLM-based approach to identifying targeted developers may incorrectly attribute toxicity or overlook implicitly targeted contributors. Consequently, our findings concern detected instances of direct contributor-directed toxicity rather than all forms of toxicity exposure.

\noindent\textbf{Internal Validity}---Developers may stop contributing for reasons unrelated to toxicity~\cite{lin2017developer}. To mitigate this threat, we employ risk-set matching within the same project based on developer tenure, prior contributions, contribution frequency, and recent activity. However, this matching cannot account for unobserved characteristics, such as developer motivation and interpersonal relationships. Thus, we interpret our findings as associations rather than causal effects.

\noindent\textbf{External Validity}---We focus on issue and PR discussion comments, excluding toxic interactions occurring through other communication channels. The substantially smaller number of matched pairs in Non-gaming projects (114 versus 906 in Gaming projects) also limits the precision and generalizability of the corresponding developer-level findings. That said, our study covers 600 OSS projects with varying levels of development activity, and we explicitly account for the uncertainty in our developer-level estimates by reporting confidence intervals.